\documentclass[twocolumn,trackchanges]{aastex701}
\usepackage{hyperref}
\usepackage{amsmath}

\begin{document}

\title{The Dynamic Radio Sky of Post-starburst Galaxies Revealed by VLASS}

\author[orcid=0009-0008-7581-3096,sname='Ferdinand']{Ferdinand}
\affiliation{Department of Astronomy, University of Illinois Urbana-Champaign, Urbana, IL 61801, USA}
\email[show]{ff10@illinois.edu}  

\author[orcid=0000-0002-4235-7337]{K. Decker French}
\affiliation{Department of Astronomy, University of Illinois Urbana-Champaign, Urbana, IL 61801, USA}
\email{deckerkf@illinois.edu}

\author[orcid=0000-0002-9471-8499]{Pallavi Patil}
\affiliation{National Radio Astronomy Observatory, 520 Edgemont Road, Charlottesville, VA 22903-2475, USA}
\email{ppatil@nrao.edu}

\author[orcid=0000-0001-9668-2920]{Jason T. Hinkle}
\altaffiliation{NHFP Einstein Fellow}
\affiliation{Department of Astronomy, University of Illinois Urbana-Champaign, Urbana, IL 61801, USA}
\affiliation{NSF-Simons AI Institute for the Sky (SkAI), 172 E. Chestnut St., Chicago, IL 60611, USA}
\email{jhinkle6@illinois.edu}

\author[orcid=0000-0001-9584-2531]{Dillon Z. Dong}
\affiliation{National Radio Astronomy Observatory, 1003 Lopezville Road, Socorro, NM 87801, USA}
\email{ddong@nrao.edu}

\author[orcid=0000-0001-9042-965X]{Samaresh Mondal}
\affiliation{Department of Astronomy, University of Illinois Urbana-Champaign, Urbana, IL 61801, USA}
\email{samaresh@illinois.edu}

\author[orcid=0009-0004-0436-0932]{Yashasvi Moon}
\affiliation{Department of Astronomy, University of Illinois Urbana-Champaign, Urbana, IL 61801, USA}
\email{ymoon@illinois.edu}

\author[orcid=0000-0001-7883-8434]{Kate Rowlands}
\affiliation{AURA for ESA, Space Telescope Science Institute, 3700 San Martin Drive, Baltimore, MD 21218, USA}
\affiliation{William H. Miller III Department of Physics and Astronomy, Johns Hopkins University, Baltimore, MD 21218, USA}
\email{krowlands@stsci.edu}

\author[orcid=0009-0005-1158-1896]{Margaret Shepherd}
\affiliation{Department of Astronomy, University of Illinois Urbana-Champaign, Urbana, IL 61801, USA}
\email{ms169@illinois.edu}

\author[orcid=0000-0003-1535-4277]{Margaret E. Verrico}
\affiliation{Department of Astronomy, University of Illinois Urbana-Champaign, Urbana, IL 61801, USA}
\email{verrico2@illinois.edu}


\begin{abstract}

Large radio surveys provide a powerful view of the dynamic radio sky, enabling studies of accretion, jet evolution, and transient phenomena. Post-starburst (PSB) galaxies are important laboratories as they are thought to be a transitional phase between star-forming and quiescent systems, where active galactic nuclei (AGN)-driven quenching may occur and where enhanced rates of tidal disruption events (TDEs) have been observed. We perform a systematic search for radio variability in 5039 PSB galaxies using multi-epoch observations from the Very Large Array Sky Survey, probing radio variability on timescales of $\sim8.5$ years. We identify 16 radio variable sources, comprising 6 AGNs, 3 TDEs, and 7 unclassified sources. 
Optical spectroscopic diagnostics place most radio variable sources within the AGN or composite regions of the Baldwin–Phillips–Terlevich (BPT) and $\rm W(H\alpha)$ versus [\ion{N}{2}]$\rm/H\alpha$ (WHAN) diagrams, while revealing two strong new TDE candidates and one additional tentative candidate. Relative to the parent PSB sample, the age and specific star-formation-rate distributions of the radio variable sources are statistically indistinguishable, suggesting that radio variability may trace intermittent AGN activity throughout the PSB phase. Whether these compact radio variable sources will evolve into the more luminous radio galaxies commonly observed in massive quiescent systems remains an open question.

\end{abstract}

\keywords{\uat{Post-starburst galaxies}{2176}; \uat{Extragalactic radio sources}{508}; \uat{Radio transient sources}{2008}; \uat{E+A galaxies}{424}; \uat{Active galactic nuclei}{16}; \uat{Tidal disruption}{1696}}

\section{Introduction} \label{sec:introduction}

The dynamic sky provides a view of a wide variety of energetic astronomical phenomena. Synoptic time-domain surveys at optical wavelengths \citep[e.g.,][]{Law2009_PTF, Chambers2016_PANSTARRS, Kochanek2017_ASASSN, Tonry2018_ATLAS, Bellm2019_ZTF}, ultraviolet wavelengths \citep[e.g.,][]{Gezari2013_GALEXTDS}, X-ray wavelengths \citep[e.g.,][]{Matsuoka2009_MAXI,Predehl2021_eROSITA,Yuan2025_EP}, and $\gamma$-ray wavelengths \citep[e.g.,][]{Michelson2010_Fermi, Krimm2013_SwiftBAT, Atteia2022_SVOM}, have discovered and characterized large populations of transient and variable sources. In comparison, the dynamic radio sky at GHz frequencies remains relatively underexplored, despite several systematic searches for radio transients and variables \citep[e.g.,][]{Thyagarajan2011, Mooley2016, Hancock2016}. 
This limitation is particularly important because radio emission can penetrate dense columns of gas and dust that obscure optical and X-ray emission and trace synchrotron radiation from shocks, winds, and jets, allowing radio surveys to reveal otherwise hidden populations of active galaxies and transient phenomena \citep[see][]{Kochanek2011, Jencson2018, Schroeder2022, Leung2026}.

This picture is now changing with the advent of sensitive, wide-field centimeter-wavelength facilities and dedicated radio time-domain surveys. Facilities such as the Karl G. Jansky Very Large Array \citep[VLA;][]{Perley2011_VLA}, the Australian Square Kilometre Array Pathfinder \citep[ASKAP;][]{Johnston2008_ASKAP}, and MeerKAT \citep{Jonas2016_MeerKAT} provide the sensitivity and field of view needed to explore the variable radio sky over multiple repeat visits. Earlier large-area surveys, such as the Faint Images of the Radio Sky at Twenty Centimeters \citep[FIRST;][]{Becker1995} and the NRAO VLA Sky Survey \citep[NVSS;][]{NVSS}, provide valuable reference epochs for identifying long-term radio variability when compared with more recent surveys. Now, modern dedicated time-domain programs, including the ASKAP Variables and Slow Transients survey \citep[VAST;][]{Murphy2013_VAST}, the MeerKAT ThunderKAT program \citep{Fender2016_ThunderKAT}, and the Very Large Array Sky Survey \citep[VLASS;][]{Lacy2020}, are further opening the discovery space for radio transients and variables on timescales from milliseconds (e.g., fast radio bursts) to years (e.g., active galactic nuclei). 

The dynamic radio sky consists predominantly of active galactic nuclei \citep[AGN; e.g.,][]{Mooley2016, Nyland2020, Ruiter2026}. Radio variability in AGNs can arise from several mechanisms, including interstellar scintillation, extreme scattering events, shocks propagating through young and relativistic jets/outflows, and jet precession, and can produce variability over timescales from days to decades \citep[see][and references therein]{Mooley2016}. A significant fraction of the compact radio sources population have short lifetimes of $\lesssim 10^3 \ \rm years$ \citep{An2012}, and may be a part of a relatively short AGN duty cycle of $\sim 10^4$--$10^5$ years \citep{An2012, Schawinski2015}. Radio variability on timescales of years to decades can identify sources in the early stages of compact radio emission, with newly-launched outflows, and provides a useful constraint of AGN activity, particularly in galaxies where weak radio emission alone cannot distinguish AGN activity from star formation. In the context of galaxy evolution, radio-loud AGN are particularly important because mechanical energy from jets is thought to regulate gas cooling and help maintain quiescence in massive galaxies \citep{Croton2006, Heckman2014, Hardcastle2020}. This radio-mode or kinetic feedback is a key ingredient in cosmological simulations such as IllustrisTNG \citep{Weinberger2017_TNG1, Pillepich2018_TNG2}, SIMBA \citep{Romeel2019_SIMBA}, and COLIBRE \citep{Schaye2026_COLIBRE}, where black hole feedback is required to suppress star formation and maintain massive quiescent galaxies. Radio variable AGNs therefore provide a useful time-domain probe of black hole activity during phases when galaxies are quenching or maintaining quiescence.

Tidal disruption events (TDEs) are another source of nuclear radio variability. In a TDE, a star is disrupted by a supermassive black hole (SMBH), producing a luminous flare powered by accretion onto the black hole \citep[e.g.,][]{Hills1975, Rees1988}. Observationally, TDEs are most commonly identified through optical/UV \citep[e.g.,][]{Gezari2012, Holoien2014, Short2020_TDE2018hyz, Velzen2021} or soft X-ray emission \citep[e.g.,][]{Komossa1999,Lin2015,Sazonov2021}. The synchrotron radio emission of a TDE comes from an outflow or jet that shocks the surrounding medium \citep[e.g.,][]{Alexander2020}. Radio emission can appear significantly later than the optical flare and remain detectable for years as the outflow interacts with the circumnuclear medium (CNM). For example, ASASSN-15oi was initially undetected in the radio but showed a flare six months after discovery, followed by a second, brighter flare years later \citep{Horesh2021}. AT 2018hyz showed an even more delayed radio brightening, first detected at $\sim972$ days after disruption and continuing to rise in radio observations out to at least $\sim2160$ days, consistent with either a mildly relativistic outflow launched long after the disruption or an off-axis relativistic jet becoming visible at late times \citep{Cendes2022,Sfaradi2024_TDE2018hyz,Cendes2026_TDE2018hyz}. 

Larger late-time follow-up samples now suggest that delayed radio emission may be common among optically selected TDEs $(\sim 40\%)$, with detections hundreds to thousands of days after discovery \citep{Cendes2024, Goodwin2025}. 
In parallel, wide-field radio surveys have begun to demonstrate a less biased census of radio emission from known TDEs without relying on targeted follow-up observations \citep{Anumarlapudi2024}. Such surveys have also proven to discover new TDEs through searches for radio transients followed by cross-matching with optical data \citep{Somalwar2025}. 
Similarly, \citet{Dykaar2024} identified 12 radio-bright TDE candidates through a search for radio variability in the VAST Pilot Survey, using radio observations alone without requiring optical flares.
These searches suggest that radio emission may be common in the TDE population and highlight the role of wide-field radio surveys in TDE discoveries. The origin of these delayed radio flares remains debated, with possible explanations including delayed outflow launching, off-axis jets, or wind interaction with a dense interstellar medium. Measuring the rates and host galaxy properties of radio-emitting TDEs is therefore important for determining how common delayed radio emission is and what environments favor it.

In this work, we focus on radio variability in post-starburst (PSB) galaxies. PSBs are galaxies that have recently experienced a burst in star formation but now have low or declining star formation rates \citep{Dressler1983,Couch1987,Zabludoff1996,French2021}. They are particularly useful for studying both the end of star formation and the black hole activity that may occur during or after quenching. PSBs are also strongly overrepresented among TDE hosts, with inferred TDE rates enhanced relative to the general galaxy population \citep[e.g.,][]{Arcavi2014, French2016, Law-Smith2017, Margaret2026}. This makes them promising targets for identifying radio TDEs, particularly events with missed or obscured optical flares.

At the same time, radio variability in PSBs is not uniquely associated with TDEs. AGN can also produce radio flares, making them a source of contamination in radio TDE searches. 
Observations at other wavelengths have found evidence that AGN activity in PSBs is typically low-luminosity, in studies using X-rays \citep[e.g.,]{Lanz2022, Almaini2025} and infrared emission line tracers \citep{Smercina2018}.
Optical emission-line diagnostics have also revealed weak, Low-Ionization Nuclear Emission-line Region (LINER)-like emission in PSBs \citep{Yan2006,Yang2006}, although such emission is not necessarily powered by AGNs \citep{Fernandes2011,Yan2012, Rich2015, Ji2020}. While obscured AGN appear to be uncommon in some PSB samples \citep{Smercina2018}, mid-infrared studies suggest that the incidence of AGN in PSBs may be underestimated by optical diagnostics due to dust obscuration \citep{Alatalo2017}, and some PSBs show evidence for high obscuration in their X-ray spectra \citep{Lanz2022}. Radio variability therefore provides a complementary way to identify black hole activity in recently quenched galaxies, even in the presence of heavy obscuration, while also testing whether such activity is connected to the shutdown of star formation or instead occurs intermittently after the starburst has faded.

Previous work by \cite{French2025} used FIRST, the first epoch of VLASS, and targeted VLA observations to study 4 radio-brightened PSB galaxies. Here, we extend this approach using subsequent VLASS epochs, providing a years-long radio variability baseline to find a wider range of variable sources in a larger spectroscopically selected PSB sample. 

In Section~\ref{sec:sample_select}, we describe the selected PSB galaxy sample used in this work. In Section~\ref{sec:VLASS_Obs}, we describe the VLASS data used in this work and our method to find radio variables. In Section~\ref{sec:Results}, we present the radio variable sources and examine their radio and host galaxy properties. In Section~\ref{sec:discussion}, we discuss potential TDE candidates and implications of AGN activity for the host PSB galaxies based on our radio variable sources, and summarize our conclusions in Section~\ref{sec:conclusion}.

\section{Sample Selection} \label{sec:sample_select}

We use a combined sample of 5039 PSB galaxies from three different PSB catalogs in the literature. All three use Sloan Digital Sky Survey (SDSS) single-fiber optical spectroscopy from the SDSS main galaxy spectroscopic sample \citep{Strauss2002, Aihara2011} as their parent sample. (1) We use galaxies selected using an E+A method from \citet{French2018}, which were required to have strong Balmer absorption (Lick H$\delta_{\rm A} - \sigma_{H_{\delta_{\rm A}}}> 4 \rm \AA$) and weak to absent H$\alpha$ emission equivalent width (H$\alpha \ \rm EW < 3 \rm \AA$ in emission). (2) We include galaxies selected using a Principal Component Analysis (PCA) method from \citet{Wild2007, Wild2009}. (3) We include shocked PSB galaxies (SPOGs) from \citet{Alatalo2016}, selected to have strong Balmer absorption and emission line ratios consistent with shocks. 
These catalogs exhibit significant overlap and were previously assembled and utilized in searches for past AGN activity and radio variability in PSB galaxies \citep{French2023, French2025}. The parent sample contains 2935 PCA-only sources, 393 (E+A)-only sources, and 694 SPOG-only sources. In addition, 665 sources are classified as both PCA and E+A, 295 as both PCA and SPOG, 14 as both E+A and SPOG, and 43 as all three classes (PCA, E+A, and SPOG).

Each sample selects a different but overlapping subset of PSB galaxies. The E+A selection has the strictest selection against nebular emission, which has the effect of also selecting against galaxies with Seyfert-like emission. The SPOG sample allows for galaxies to have stronger emission, if the line ratios are consistent with shocks (which overlap with AGN), allowing for more narrow line AGN. The PCA selection primarily uses the strength of the Balmer break and the strength of Balmer absorption, and can select younger post-burst sources while also allowing for emission from residual star formation, AGN, or shocks. Any differences in the AGN identified in these populations may be due to different selection effects against AGN, as well as differences in the ongoing star formation rates and post-burst ages in these samples. By combining these samples, we allow for PSBs over a wide range of post-burst ages, and with varying approaches to select against ongoing starbursts to encompass the entire PSB population including galaxies with AGN.

\section{VLASS Observations} \label{sec:VLASS_Obs}

\subsection{The Very Large Array Sky Survey}

VLASS is an S-band (2-4 GHz) radio continuum survey carried out with the VLA \citep{Lacy2020, Lacy2022}. The survey covers the sky north of declination $-40^{\circ}$, corresponding to an area of approximately $34,000 \ \rm deg^2$. Each full VLASS epoch reaches a typical root mean square (rms) sensitivity of about $130 \ \rm \mu Jy \ beam^{-1}$, with an angular resolution of approximately $3''$. 
From September 2017 to February 2026, VLASS completed three full epochs, Epochs 1, 2, and 3, and a half-coverage fourth epoch (Epoch 4.1; $\sim17,000~\mathrm{deg}^2$), providing a temporal baseline of up to 8.5 years. In this work, we used VLASS Epoch 1 catalog measurements \citep{Gordon2020} and VLASS image data from Epoch 1 through Epoch 4.1 to characterize radio emission and variability in our galaxy sample (see Section \ref{subsec:catalog}). We perform flux measurements directly on the VLASS images at the positions of the target galaxies (described in Section \ref{subsec:flux_dens_meas}) as only the first two epochs of catalog data were readily available at the start of this work.

\subsection{Catalog and Image Data} \label{subsec:catalog}

We queried the 5039 PSB galaxies in our sample and obtained the available VLASS Epoch 1 catalog data for each galaxy location and the Canadian Initiative for Radio Astronomy Data Analysis\footnote{\url{https://cirada.ca}} \citep{Gordon2020, Gordon2021}. We downloaded the available $2' \times 2'$ cutout \textit{Quick Look} (QL) and \textit{Single Epoch} (SE) images from Epoch 1 to Epoch 4.1 around each galaxy location via the Canadian Astronomy Data Center through \texttt{astroquery.cadc.Cadc}. We preferentially use SE images whenever available, as discussed in more detail in Section~\ref{subsec:flux_dens_meas}.

\subsection{Flux Density Measurements} \label{subsec:flux_dens_meas}


Not all 5039 galaxies in our sample have corresponding catalog measurements in VLASS, and catalog products for VLASS Epochs 3 and 4.1 were not yet publicly available at the time of this work. We therefore re-estimate the radio flux densities directly from the VLASS image cutouts. Although all 5039 galaxies have coverage in at least one VLASS epoch, not all cutout images are suitable for reliable flux-density measurements. We exclude: (1) cutout images that do not have the standard $2' \times 2'$ size, since these are typically located near the edges of VLASS tiles and can yield unreliable flux estimates; (2) images with local background levels exceeding $0.3\ \mathrm{mJy\ beam^{-1}}$; and (3) QL images when corresponding SE images are available. Using these criteria, we found 7 sources with 0 epochs coverage, 1 source with 1 epoch coverage, 34 sources with 2 epochs coverage, 2605 sources with 3 epochs coverage, and 2392 sources with 4 epochs coverage.

For each image source, the integrated flux density is estimated by fitting a two-dimensional Gaussian model using \texttt{astropy.modeling.models.Gaussian2D}. We fit a two-dimensional Gaussian and a first-order background plane simultaneously. We center the radio peak search on the target coordinates and allow the fitted centroid to move by up to two pixels along each image axis from the initial radio peak. The integrated flux density is computed as
$S_{\mathrm{int}} = A \frac{\Omega_{\mathrm{src}}}{\Omega_{\mathrm{beam}}}$,
where $A$ is the fitted peak amplitude above the fitted local background in $\rm Jy \ beam^{-1}$, $\Omega_{\mathrm{src}}=2\pi\sigma_{x}\sigma_{y}$ is the fitted source area, and $\Omega_{\mathrm{beam}}=2\pi\sigma_{\mathrm{maj}}\sigma_{\mathrm{min}}$ is the synthesized beam area. We constrain the
fitted widths $\sigma_x$ and $\sigma_y$ to 0.5--2 times the
corresponding major- and minor-axis beam widths, respectively. We constrain the fitted peak amplitude to $A \geq 0$. Although this constraint can bias fitted flux densities upward at low signal-to-noise ratios (SNR), we flag low-SNR measurements using the criteria in Table~\ref{tab:single_epoch_rules} and describe below how these flags are used in the variability analysis in Section~\ref{subsec:var_metrics}.

We assume a constant rms noise within the cutout region. The local background is estimated as the rms from pixels outside a circular source mask centered on the target position, with a radius equal to twice the full width at half maximum (FWHM) of the synthesized beam $(r=2 \times \rm FWHM_{beam})$. Bright background pixels exceeding $3\sigma$ are excluded using \texttt{astropy.stats.sigma\_clip}.

The uncertainty in the integrated flux density is estimated using an empty-aperture method. Uncertainties derived from the Gaussian fit are found to be smaller than the observed scatter of flux measurements in source-free regions. We therefore adopt the empty-aperture uncertainty as a more representative estimate of the true flux-density uncertainty. Circular apertures with radius $r_{\rm ap}=1.5\times \mathrm{FWHM}_{\rm beam}$ are randomly placed outside such that no part of any aperture overlaps the source-mask region, and a background-subtracted integrated flux is computed for each aperture as
$F_{\rm empty} = \frac{\sum_i (I_i - b_{\rm med})}{\Omega_{\rm beam}}$,
where $I_i$ is the image pixel value in $\rm Jy \ beam^{-1}$, $b_{\rm med}$ is the sigma-clipped local background median, and $\Omega_{\rm beam}$ is the synthesized beam area. The integrated-flux uncertainty is then defined as the standard deviation of the resulting empty-aperture flux distribution using N=250 apertures:
$\sigma_{S_{\rm int}} = \mathrm{std}(F_{\rm empty})$. We adopt the standard deviation as the uncertainty without rescaling it to the fitted Gaussian size as we require them to be point-like (see Section~\ref{subsec:selection_crit} for further details).


As self-calibrations are not performed for QL images, we apply  corrections to their estimated flux densities according to \citet{Lacy2022}. For VLASS QL Epoch 1.1, we increase peak and integrated flux densities by 17.6\% and 11.1\% (underestimated by 15\% and 10\%), respectively, and include an 8\% systematic uncertainty. For other QL epochs, we increase peak and integrated flux densities by 8.7\% and 3.1\% (underestimated by 8\% and 3\%), respectively, and include a 5\% systematic uncertainty. We do not apply any corrections to SE data.


Moreover, each epoch measurement is assigned a quality flag based on the SNR, Gaussian-fit quality, and several flux-density sanity checks designed to identify potentially unreliable measurements. These quality flags are intended as conservative indicators for transient and variability searches and are summarized in Table~\ref{tab:single_epoch_rules}. We assign \textit{Caution} flags to be careful of faint sources as Gaussian fits may not be reliable on low fluxes. The \textit{Bad} flags are to indicate non-detections and imaging artifacts, such as stray lights from a bright source outside of the cutout image. Because a non-detection can help identify a source that appears or fades between epochs, we consider some \textit{Bad}-flagged measurements during initial screening (Section~\ref{subsec:var_metrics}). We describe the final vetting through visual inspection of the candidate images and light curves in Section~\ref{subsec:selection_crit}. The adopted thresholds are inspired by \citet{Ruiter2026} and adjusted for the characteristics of our VLASS data and measurements.

We assign additional \textit{Caution} flags to identify sources for which variability estimates may be unreliable due to poor Gaussian fits or source contamination. First, when a counterpart is available in the VLASS Epoch~1 catalog, sources satisfying $f_{\mathrm{est}} / f_{\mathrm{catalog}} > 3$ are flagged as \textit{Caution}, since such large discrepancies may indicate poor Gaussian fits, extended emission, or imaging artifacts. Second, we search for nearby bright sources within the cutout images. A source is flagged as \textit{Caution} for possible contamination when an additional source outside the target aperture satisfied $S_\mathrm{Peak, outside} > 1.25 \times S_\mathrm{Peak, target}$ and $S_\mathrm{Peak, outside} > 1.5\ \mathrm{mJy\ beam^{-1}}$. These criteria are adopted conservatively to identify cases where sidelobes, blending, or nearby bright emission could bias the measured flux density.

Using these criteria, 570 sources out of the 5039 galaxies are assigned as \textit{Good}/\textit{Caution} flag in at least one VLASS epoch and 453 sources are assigned as \textit{Good}/\textit{Caution} flag in at least two VLASS epochs. In particular, Epoch 1 contains 4742 \textit{Bad}, 94 \textit{Caution}, and 397 \textit{Good} quality flags. Epoch 2 contains 4745 \textit{Bad}, 89 \textit{Caution}, and 377 \textit{Good} quality flags. Epoch 3 contains 4688 \textit{Bad}, 98 \textit{Caution}, and 358 \textit{Good} quality flags. Epoch 4.1 contains 2276 \textit{Bad}, 50 \textit{Caution}, and 195 \textit{Good} quality flags. It must be noted that the vast majority of the \textit{Bad} flag sources are non-detections or artifacts.

\begin{deluxetable*}{ll}
\tablecaption{Single-epoch measurement quality flags\label{tab:single_epoch_rules}}
\tablehead{
\colhead{Flag} & \colhead{Criteria}
}
\startdata
Bad &
$\mathrm{SNR}_{\rm peak} < 3$ \\
&
$\chi^2_{\mathrm{fit}} \ge 20$ \\
&
$S_{\rm int} < \sigma_\mathrm{background}$ \\
&
$S_\mathrm{Peak} < 1\ \mathrm{mJy\ beam^{-1}}$ and $S_{\rm int} < 5\ \mathrm{mJy}$ \\
\hline
Caution &
$3 \le \mathrm{SNR}_{\rm peak} < 5$ \\
&
$7.5 \le \chi^2_{\mathrm{fit}} < 20$ \\
&
$\chi^2_{\mathrm{fit}} < 0.5$ \\
&
$S_{\rm int} < 1\ \mathrm{mJy}$ \\
&
$S_\mathrm{Peak} < 1.5\ \mathrm{mJy\ beam^{-1}}$ and $S_{\rm int} < S_\mathrm{Peak}$ \\
& $S_{\rm int}/S_\mathrm{Peak} > 2.5$ \\
\hline
Good &
$\mathrm{SNR}_{\rm peak} \ge 5$ and $0.5 \le \chi^2_{\mathrm{fit}} \le 7.5$
\enddata
\end{deluxetable*}

\subsection{Variability Metrics} \label{subsec:var_metrics}
We adopt three variability metrics: the variability statistic ($V_s$), the modulation index ($m$), and the variability significance statistic ($\eta$).

The variability statistic,
\begin{equation}
    V_s = \frac{S_{\max} - S_{\min}}{\sqrt{\sigma_{\max}^2 + \sigma_{\min}^2}}
\end{equation}
quantifies the difference between the maximum and minimum measured flux densities relative to their uncertainties, where $S_{\max}$ and $S_{\min}$ are the maximum and minimum measured flux densities and $\sigma_{\max}$ and $\sigma_{\min}$ are their corresponding uncertainties. 

The modulation index,
\begin{equation}
    m = \frac{\mathrm{std}(S)}{S_{\mathrm{mean}}}
\end{equation}
measures the fractional variability amplitude, where $\mathrm{std}(S)$ is the standard deviation and $S_{\mathrm{mean}}$ is the mean flux densities of the available multi-epochs of VLASS.

The variability significance statistic,

\begin{equation}
    \eta = \frac{1}{N-1} \sum_i \frac{(S_i - \bar{S}_w)^2}{\sigma_i^2}
\end{equation}
is defined as a reduced-$\chi^2$ statistic with respect to the weighted mean flux density, where $S_i$ is the integrated flux in epoch $i$, $\sigma_i$ is the corresponding flux density uncertainty, and $\bar S_w = \frac{\sum_i S_i/\sigma_i^2}{\sum_i 1/\sigma_i^2}$ is the weighted mean flux. To evaluate the significance of variability under the null hypothesis of constant flux density, we converted $\eta$ to a survival-function $p$-value,
\begin{equation}
    p_{\eta} = P(\chi^2_{\nu} \ge \eta\nu) = \mathrm{sf}(\eta\nu,\nu),
\end{equation}
where $\nu = N-1$ is the number of degrees of freedom and $N$ is the number of included epochs.

These metrics are widely used to identify candidate variable and transient sources \citep[e.g.,][]{Swinbank2015, Mooley2016, Rowlinson2019, Ruiter2026, Gordon2026}. Because both non-detections and unreliable fits can be flagged as \textit{Bad}, we test light curves by including the \textit{Bad} epochs for sources with \textit{Good} or \textit{Caution} measurements in only one or two VLASS epochs. For example, the radio emission from a TDE could be undetected in the first two epochs and yield \textit{Good} measurements in the final two. Including the early epochs in the trial allows us to test for that rise. If the trial light curve yields $p_\eta>0.05$, we discard the \textit{Bad}-flagged measurements and recompute the variability metrics from the remaining \textit{Good} and \textit{Caution} measurements, provided at least two flux measurements remain. This limits the influence of unreliable flux estimates. A caveat is that this selection excludes 292 galaxies (5.8\% of 5039 galaxies) due to imaging artifacts and stray-light contamination, potentially reducing our completeness, however such artifacts would be discarded during additional screening and visual inspection (Section~\ref{subsec:selection_crit}). 
This selection process resulted in 515 sources with finite values of $\eta$, $V_s$, and $m$ and their distributions are shown in Figure~\ref{fig:var_metrics}. 


\subsection{Selection Criteria} \label{subsec:selection_crit}

Based on the three variability metrics, we classified sources satisfying 
\begin{equation}
    p_{\eta} \leq 0.05 \quad \rm AND \quad (V_s \geq 4\ \ \mathrm{OR}\ \ m \geq 0.10)
\end{equation}
as \textit{possibly variable}, while all remaining sources were classified as \textit{non-variable}. The threshold $p_{\eta} \leq 0.05$ corresponds to rejecting the null hypothesis of constant flux density at the 95\% confidence level, while the criterion $V_s \geq 4$ follows \cite{Mooley2016}, who adopted a similar $\sim95\%$ confidence threshold for identifying variable sources. Although \cite{Mooley2016} adopted a more conservative modulation index threshold of $m > 0.26$, we used $m \geq 0.10$ as a more inclusive initial screening threshold to retain moderately variable candidates.

Sources previously flagged as \textit{Caution} and \textit{Bad} were treated with additional care, as their variability metrics may be unreliable due to extended emission, poor fitting, nearby-source contamination, or imaging artifacts. In addition, sources were excluded from the final shortlist if their cross-matched VLASS Epoch~1 catalog flags indicated unreliable source detection \citep{Gordon2021}, specifically if $\texttt{Duplicate\_flag} \geq 2$, $\texttt{Quality\_flag} \neq (0|4)$, or $\texttt{Source\_Code}==\text{'E'}$. The final selection of candidates was subsequently performed by visual inspection of all \textit{possibly variable} sources. Vetted candidates were required to appear as compact, point-like sources at the VLASS resolution\footnote{The median ratio of the fitted Gaussian width to the beam size is 1.07 among the \textit{Good} and \textit{Caution} epochs}, and this test serves as a check in addition to removing sources with the extended flag described above. We visually inspected both the images and light curves to see apparent changes in flux density.

\section{Results} \label{sec:Results}




\subsection{Radio Variable Source Identification} \label{subsec:radio_var_identification}

\begin{figure}
    \centering
    \includegraphics[width=\linewidth]{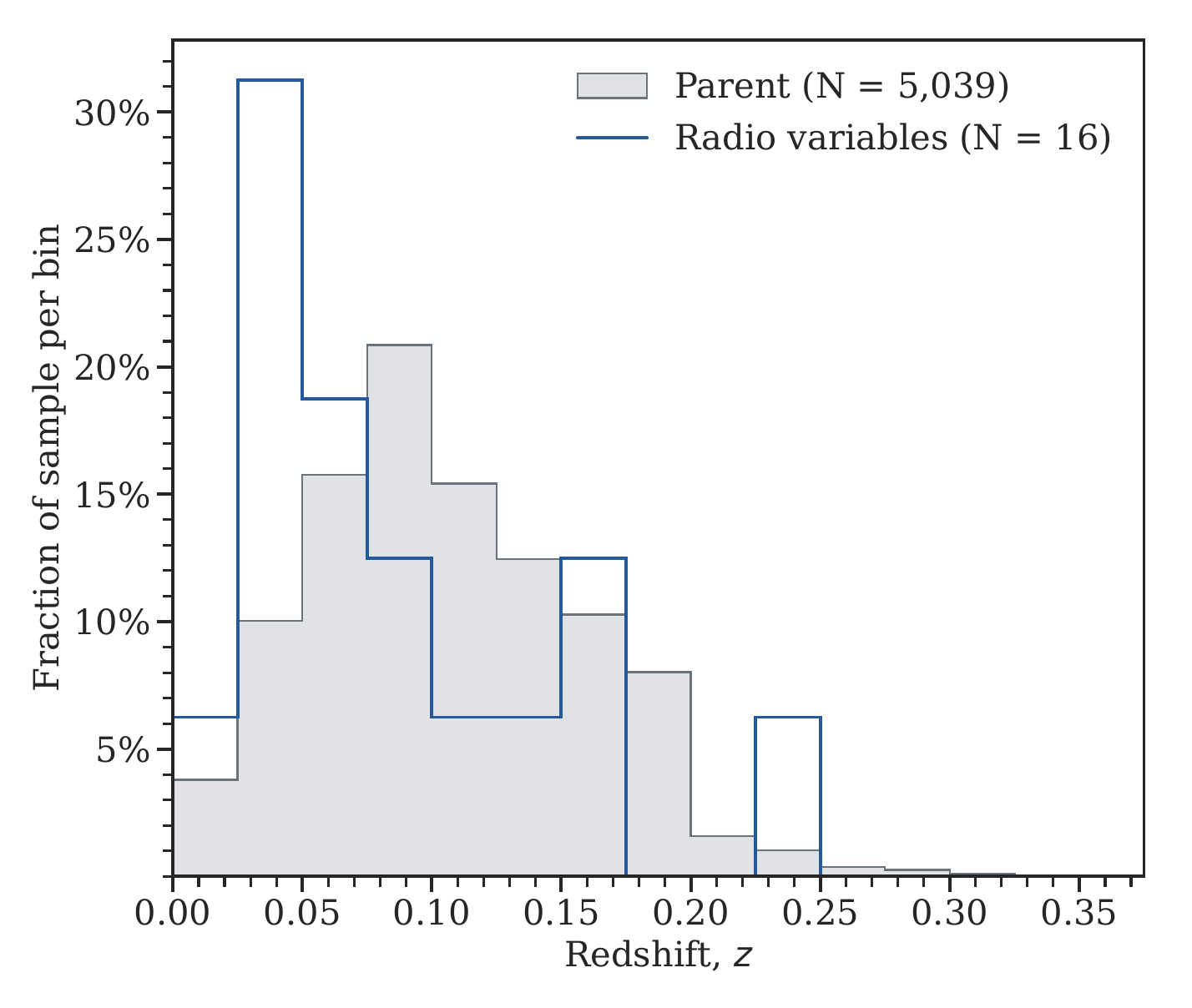}
    \caption{Redshift distributions of the parent PSB sample (gray filled histogram) and the 16 radio variable sources (blue outlined histogram). The radio variable sources are preferentially found at lower redshifts compared to the parent population $(p_{\rm KS}^{\rm BH} < 0.05)$.}
    \label{fig:redshift_histogram}
\end{figure}

Applying the variability selection criteria described in Section \ref{subsec:var_metrics} and \ref{subsec:selection_crit}, we identified 113 sources as possibly variable. After visual inspection and assessment of VLASS \textit{Caution} and \textit{Bad} flags, 16 sources were classified as radio variable sources, corresponding to $\sim0.32 \pm 0.08\%$ (16 out of 4997 galaxies, with coverage in at least three VLASS epochs). Throughout the remainder of this work, we adopt this sample of 4997 galaxies as the reference parent PSB sample unless otherwise stated. Given our conservative selection approach and the cadence and sensitivity of VLASS, the variability fraction can be treated as a lower limit. Rejected candidates include cases where bright imaging artifacts or stray light is bright enough to be flagged as \textit{Caution} or they contaminated a real source in some of the epochs. For sources with extended emission, the fitted Gaussian widths sometimes varied between epochs, producing apparent changes in integrated flux density. The VLASS images and light curves of each source are shown in Figure \ref{fig:vlass_images_1} and \ref{fig:vlass_images_2}. 

We explore the impact of redshift distributions on VLASS detectability. Figure~\ref{fig:redshift_histogram} compares the redshift distributions of the radio variable sources and the parent PSB sample, showing that the former is skewed toward lower redshifts. Note that because we consider the statistical significance of many comparisons in this work, we use Kolmogorov–Smirnov (KS) tests, with $p$-values adjusted using the Benjamini–Hochberg False Discovery Rate correction throughout. For this comparison, we find $p_{\rm KS}^{\rm BH} = 0.037 < 0.05$ and summarize it in Table~\ref{tab:ks_tests}. This result suggests an observational bias toward nearby sources, and given the sensitivity of VLASS, we may have an underestimation of the intrinsic radio variability fraction of the PSB population.

The final 16 radio variable sources consist of 10 PCA-only sources, 4 E+A-only sources, 1 SPOG-only source, and 1 source classified in both PCA and E+A. The corresponding radio variability fractions are $0.34 \pm 0.10\%$, $1.02 \pm 0.51\%$, $0.14 \pm 0.14\%$, and $0.15 \pm 0.15\%$, respectively. Given the small sample size, we cannot establish a preferential association between radio variability and any particular PSB population.


To investigate the nature of the 16 radio variable sources, we cross-match the final sample with several catalogs of known AGN \citep{vv10, Best2012, WISE_AGN_Catalog, Zaw2019, DeRosa2023, miliquas, Hardcastle2025, Peca2026} and the Transient Name Server (TNS)\footnote{\url{https://wis-tns.org/}}. The resulting classifications, together with the source number, coordinates, redshifts \citep{Aihara2011}, stellar masses \citep{Kauffmann2003, Brinchmann2004, Tremonti2004}, and variability metrics, are summarized in Table~\ref{tab:shortlist_var_metrics}.

We adopt a conservative AGN classification that excludes sources identified solely through type-II Seyfert or narrow-line AGN designation. This is because narrow emission-line ratios can be reproduced by other processes, including radiative shocks and post-asymptotic giant branch (AGB) stars \citep[e.g.,][]{Fernandes2011,Yan2012, Rich2015, Ji2020}. Many TDEs have been found in Seyfert or LINER-like galaxies \citep{French2020}, and thus narrow line classifications are not robust separators of AGN and TDEs\footnote{However, future work may be capable of distinguishing narrow line emission originating from TDEs or AGN \citep{Mummery2025}.}. We used \cite{Peca2026} as an initial reference and cross-checked each candidate with the original source of its reported best-class classification to ensure consistency with our conservative AGN selection. Under such criteria, we find 6 sources are classified as AGN, 3 are known TDEs, and the remaining 7 are currently unclassified. We note that these classifications are based on existing multi-wavelength identifications of AGN and TDEs. We discuss further about the potential classifications of the unclassified sources in Section~\ref{sec:possibletde}.



The six known AGNs we identified are as follows: sources \#3, \#4, \#5, \#6, \#7, \#14. Sources \#3 and \#14 were classified as low-excitation radio galaxies based on radio emission and optical diagnostics \citep{Best2012}. Source \#4 was classified as a possible Seyfert galaxy \citep{vv10} and was independently identified as an AGN candidate based on its mid-infrared colors \citep{WISE_AGN_Catalog}. Sources \#5 and \#6 were identified as type-I AGNs based on broad H$\alpha$ emission \citep{Zaw2019, Peca2026}, with source \#6 also classified as a broad-line AGN in \citet{miliquas}. Source \#7 was identified as a radio-luminous AGN based on a radio selection that uses mid-infrared photometry to exclude star-forming galaxies \citep{Hardcastle2025, Peca2026}. However, we note that source \#7's classification was primarily based on radio and may not necessarily distinguish between AGN- and TDE-powered emission. We further discuss the possibility of source \#7 as a TDE in Section~\ref{sec:possibletde}.



We have also found 5 transients from TNS: AT 2018cqh \citep[source \#1;][]{TNS_2018cqh}, AT 2018hyz \citep[source \#9;][]{TNS_2018hyz}, AT 2018mli \citep[also known as AT 2023ywx; source \#12;][]{Discovery_AT2018mli, Discovery_AT2023ywx}, AT 2023cmt \citep[source \#15;][]{TNS_AT2023cmt} and AT 2024yig \citep[source \#6;][]{TNS_2024yig}. Of these, AT 2018cqh, AT 2018hyz, and AT 2018mli have been classified as TDEs, which we discuss further below. The other two sources (AT 2023cmt and AT 2024yig) have not been classified in TNS, but AT 2024yig is known as an AGN by \citet{miliquas}.

The known TDE, AT 2018hyz, is a well-characterized optical transient that has been extensively studied across multiple wavelengths and is notable for its delayed and fast-rising radio flare \citep{TDE2018hyz_classification, Gomez2020_TDE2018hyz, Hung2020_TDE2018hyz, Short2020_TDE2018hyz, 2022ATel_TDE2018hyz, Sfaradi2024_TDE2018hyz, Cendes2026_TDE2018hyz}. The other TDE source, AT 2018cqh, is an unusual case that was not initially identified as a TDE through optical spectroscopy. Instead, it was recognized as a TDE later through archival observations and subsequent X-ray follow-up, and was also found to have a delayed and fast-rising radio flare \citep{AT2018cqh_classification, Yang2025_AT2018cqh, Wang2026_AT2018cqh}. AT 2018mli, however, does not have any comprehensive studies except for its classification by \citet{Classification_AT2018mli}. The recovery of AT 2018hyz, AT 2018cqh, and AT 2018mli demonstrates that wide-area radio sky surveys are sensitive to a diverse range of transients and variables.

A crude estimate on the rate of radio variability in the PSB sample is 16 per 4997 galaxies (our parent sample) per 8.5 years (From VLASS Epoch 1 to Epoch 4.1), which is $\sim (3.7 \pm 0.9) \times 10^{-4} \ \rm galaxy^{-1}\ yr^{-1}$. This is larger than the rate of radio flares seen by \citet{French2025} using FIRST-VLASS of $4 \times 10^{-5}$ per galaxy per year, although we expect this to be the case as the FIRST-VLASS selection required stronger variability. Additionally, the crude estimate on the rate of TDEs is 3 per 4997 galaxies per 8.5 years, which is $\sim (7.0 \pm 4.0) \times 10^{-5}\ \rm galaxy^{-1}\ yr^{-1}$. We note that both rates are likely a lower limit, given the limitations of the VLASS sensitivity, cadence, and baseline. We consider the TDE rate further in Section~\ref{sec:possibletde}. 
The possible origins of the observed radio variability are discussed further in Section~\ref{sec:discussion}.

\begin{figure*}[t]
  \gridline{
    \fig{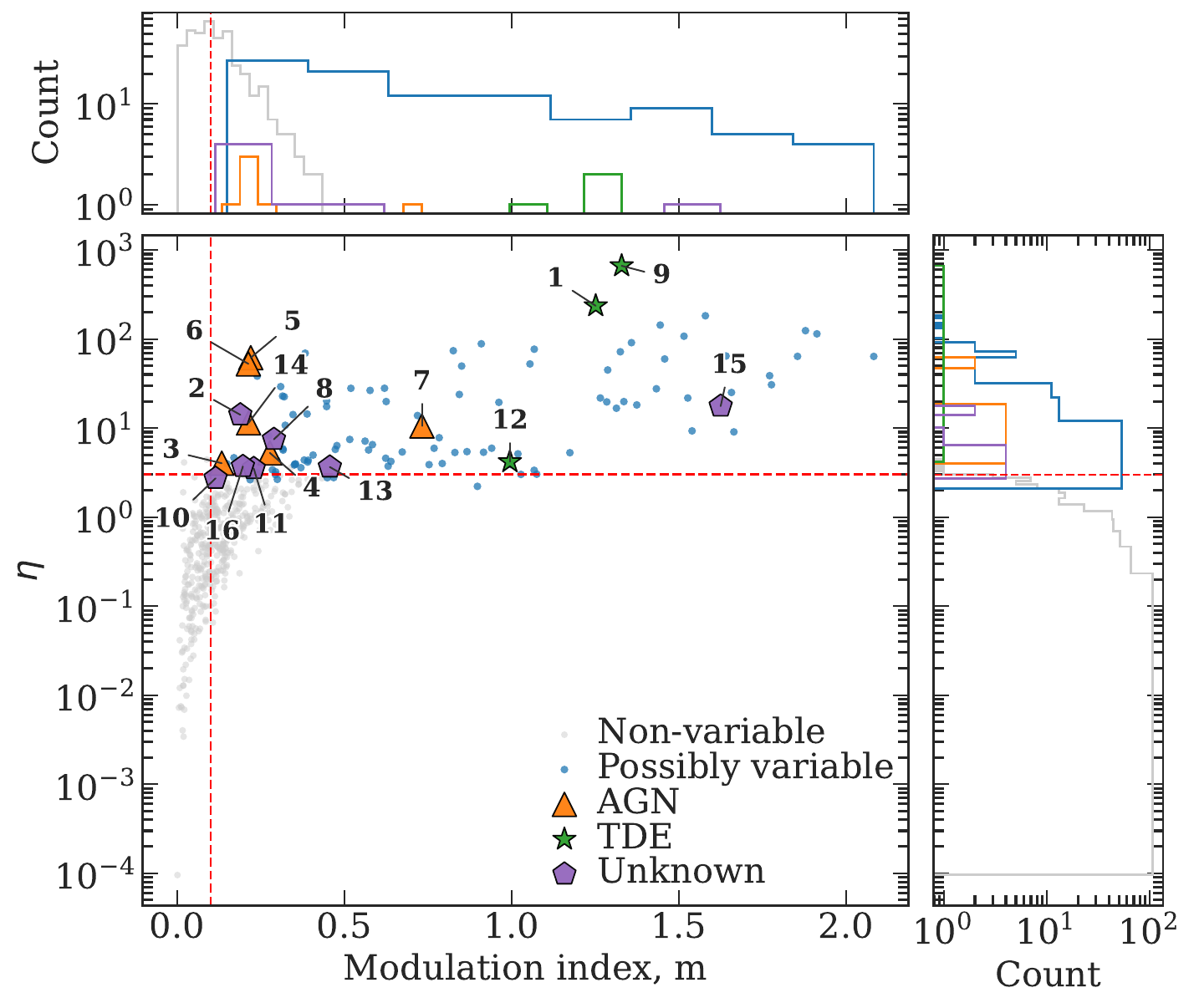}{0.5\textwidth}{}
    \fig{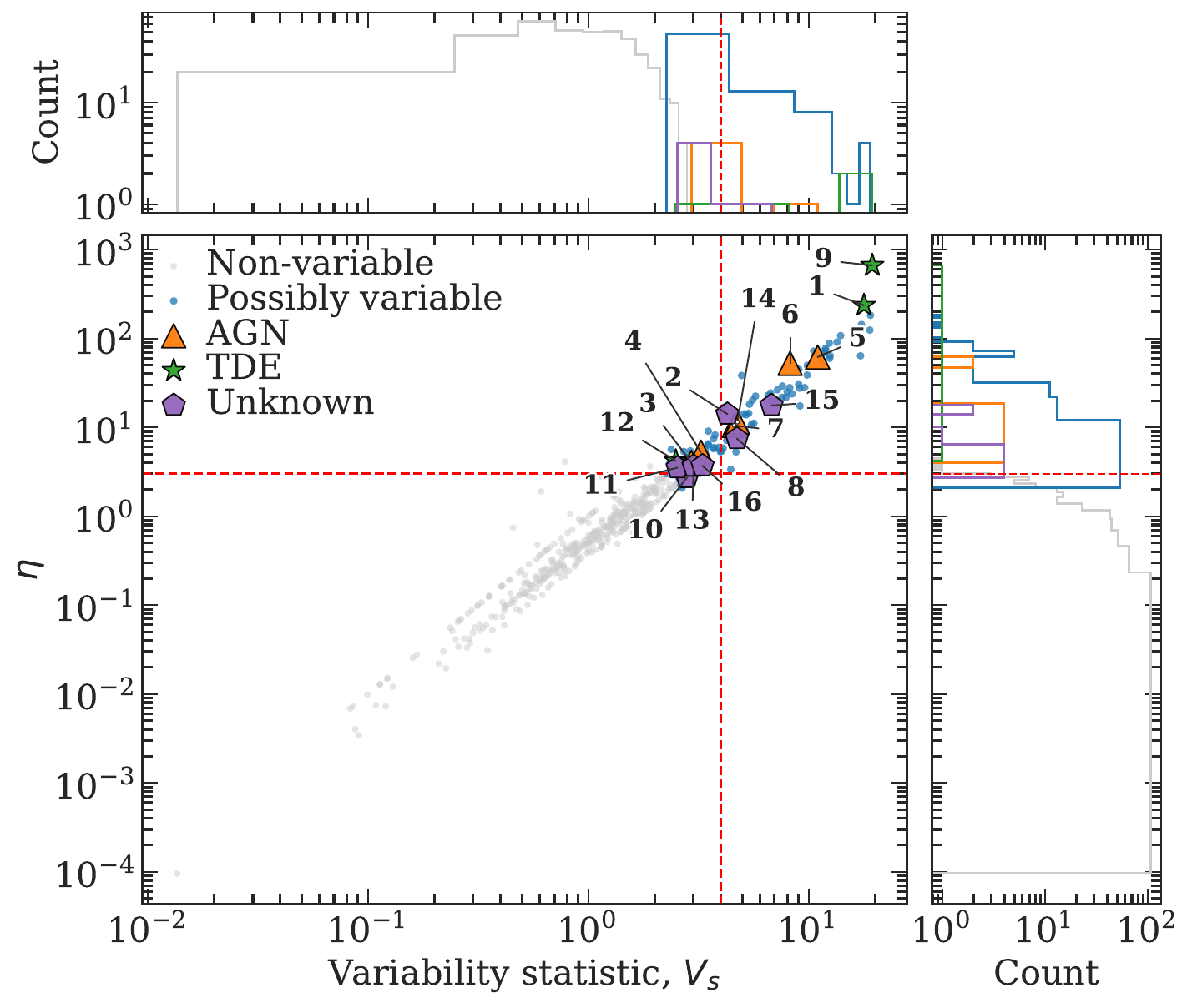}{0.5\textwidth}{}
  }

  \caption{Distribution of the variability metrics, $\eta$---$m$ (\textit{left}) and $\eta$---$V_s$ (\textit{right}), for all 515 sources with valid variability metric measurements. Gray points represent sources classified as \textit{non-variable}, blue points represent \textit{possibly variable} sources, and the highlighted points (orange triangles, green stars, and purple pentagons) represent the final radio variable sources retained after visual inspection and previously classified as \textit{AGN}, \textit{TDE}, and \textit{Unknown}, respectively. The dashed green lines mark the adopted selection thresholds of $m = 0.10$, $V_s=4$, and $\eta=2.996$ (for illustration purposes, it corresponds to $p_{\eta}=0.05$ at $\nu=2$). Histograms showing the distributions of $m$, $V_s$ and $\eta$ are displayed along the top and right of each panel. The confirmed radio variable sources are all concentrated above the adopted selection thresholds, while the majority of sources occupy the non-variable region. Known TDEs tend to have stronger variability metrics than known AGN.}
  \label{fig:var_metrics}

\end{figure*}

Figure \ref{fig:var_metrics} shows the distribution of all 515 sources with valid variability metric measurements in the $\eta$---$m$ and $\eta$---$V_s$ parameter spaces. The majority of sources cluster at low values of $\eta$, $m$, and $V_s$, occupying the lower-left regions of both panels. This concentration is consistent with a predominantly non-variable population. While many of the radio variable sources satisfy both the $m \ge 0.10$ and $V_s \ge 4$ criteria (Section \ref{subsec:selection_crit}), some are identified primarily through one metric rather than the other. Although $m$ and $V_s$ are generally correlated, several sources show elevated values in one metric but not the other. This suggests that the two metrics capture different aspects of radio variability and complement each other in the initial selection criteria.

The AGN sources span a broad range of $\eta$, $m$, and $V_s$ values, reflecting the diverse variability behavior associated with accretion and jet activity. In contrast, the TDE sources are among the most extreme variables in the sample, occupying the upper-right region of the diagram, consistent with the extreme flaring variability expected from TDEs. 

\subsection{Host Galaxy Properties} \label{subsec:host_gal_prop}

Host galaxy stellar masses, specific star formation rates (sSFR), and optical spectroscopic measurements for the radio variable sources were obtained from the Max Planck Institute for Astrophysics--Johns Hopkins University (MPA-JHU) SDSS \texttt{galSpec} catalog \citep{Kauffmann2003, Brinchmann2004, Tremonti2004}. These quantities are used to examine the locations of the radio variable hosts in stellar population and emission-line diagnostic parameter spaces. The results of the KS tests performed throughout this subsection are summarized in Table~\ref{tab:ks_tests}.

\begin{figure*}
    \gridline{
        \fig{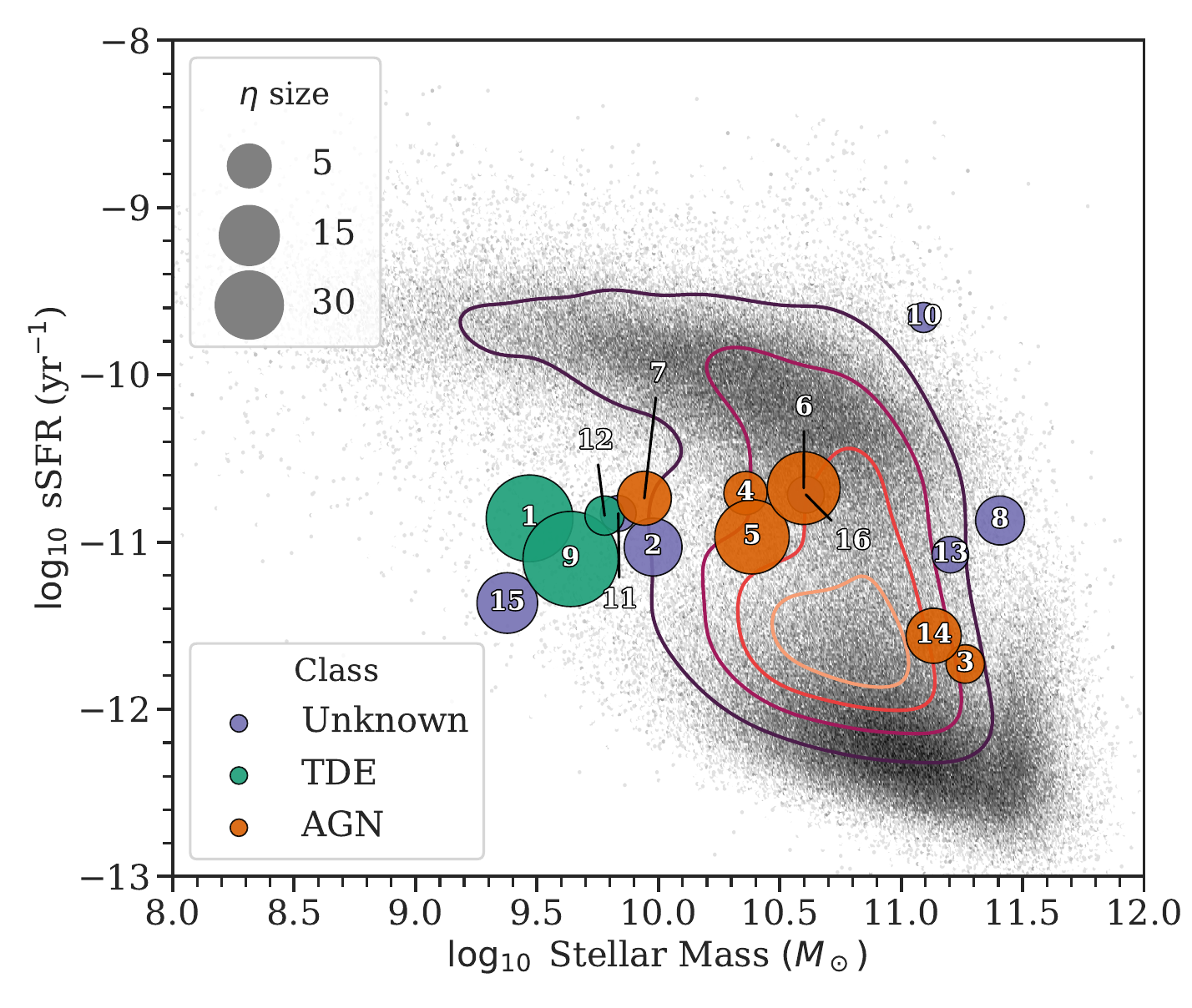}{0.5\textwidth}{}
        \fig{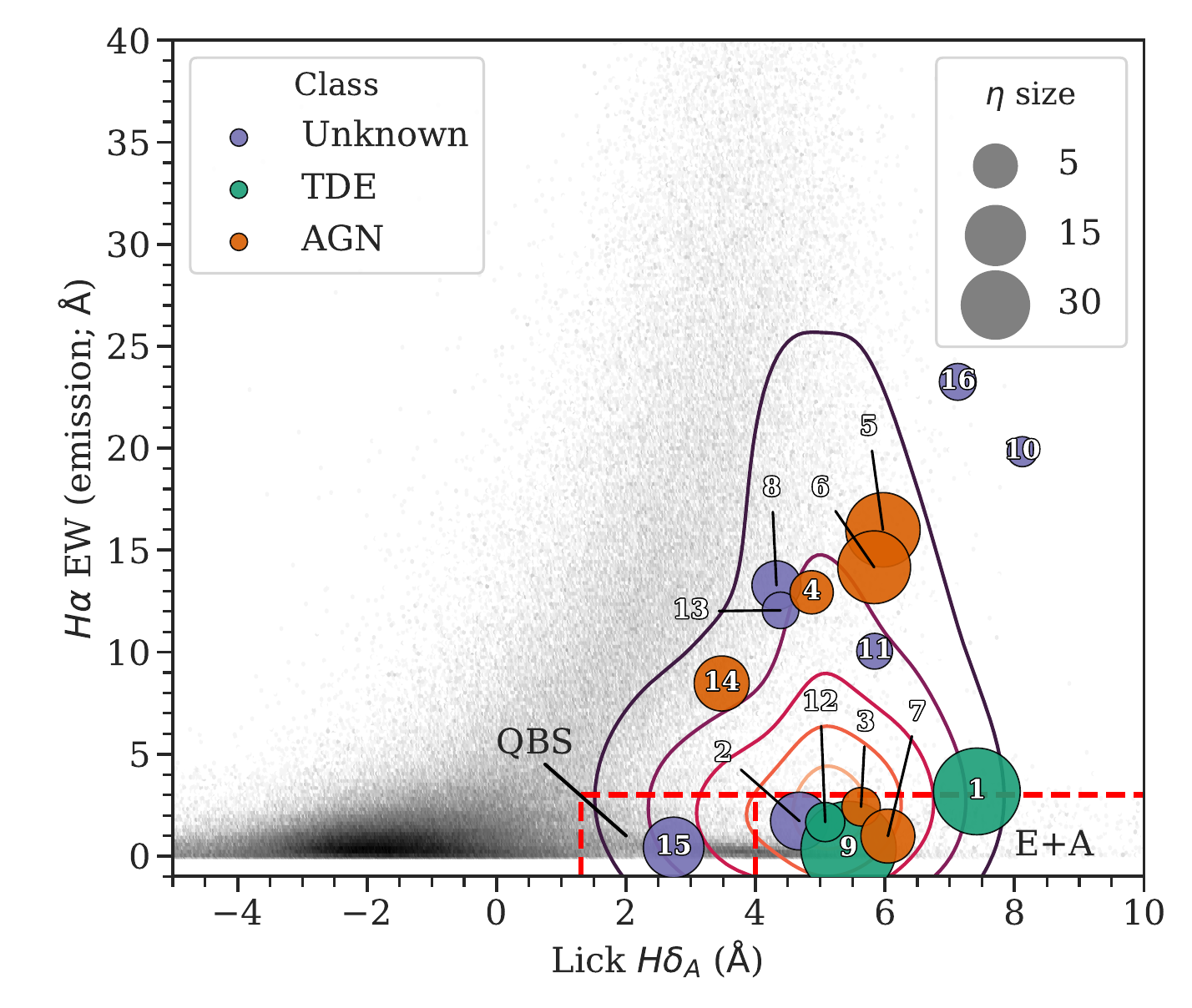}{0.5\textwidth}{}
    }
    \caption{\textit{Left}: sSFR as a function of stellar mass. \textit{Right}: H$\alpha$ equivalent width as a function of H$\delta_A$ absorption strength. Regions for quiescent Balmer-strong (QBS) galaxies $(H\alpha<3 \mathrm{\AA} \ \& \ H\delta_A >1.3 \rm \AA)$ and E+A galaxies $(H\alpha<3 \mathrm{\AA} \ \& \ H\delta_A >4 \rm \AA)$ are drawn using the red dotted lines. It must be noted that PSBs can extend beyond the E+A region due to SPOGs and PCA-selected PSBs. Colored points represent the radio variable sources classified as \textit{AGN}, \textit{TDE}, and \textit{Unknown}, while the grayscale background shows the distribution of the MPA-JHU catalog \citep{Kauffmann2003, Brinchmann2004, Tremonti2004}. Contours indicate kernel-density isodensity levels of the parent sample of PSB galaxies. Marker sizes are log-scaled with $\eta$ and numbers correspond to the source identifiers listed in Table \ref{tab:shortlist_var_metrics}. Host galaxies of known TDEs tend to have lower stellar masses than known AGN hosts.}
    \label{fig:mass_and_HaHd}
\end{figure*}

\subsubsection{sSFR and Stellar Mass} \label{subsec:ssfr-mass}

The left panel of Figure \ref{fig:mass_and_HaHd} shows the distribution of the radio variable sources in the sSFR---stellar mass parameter space. Broadly, both the radio variable sources and the parent PSB sample occupy predominantly low sSFR ($\log \rm sSFR \lesssim -10 \ yr^{-1}$), indicating that the radio variable sources are generally galaxies with suppressed ongoing star formation. The distributions of both stellar mass and sSFR (including in the 2D space) between the radio variable sources and the parent PSB sample are statistically indistinguishable $(p_{\rm KS}^{\rm BH}>0.05)$, suggesting that the radio variable sources are drawn from the same underlying population and do not exhibit significantly enhanced residual star formation. However, we find a statistically significant difference in the joint stellar mass--redshift distributions ($p_{\rm KS}^{\rm BH}<0.05$). Thus, the similarity in stellar mass between the parent PSB population and variable sources may be influenced by the underlying redshift change as discussed in Section~\ref{subsec:radio_var_identification}. A larger sample of radio variable sources may be required to determine whether subtle differences are present.

The AGN-classified sources broadly follow the distribution of the parent sample, with no clear separation between them $(p_{\rm KS}^{\rm BH}>0.05)$. The three TDEs occupy the lower mass end of the distribution and are among the least massive radio variable sources in the parent sample $(p_{\rm KS}^{\rm BH}<0.05)$, consistent with the expectations from the Hills mass limit \citep{Hills1975, Rees1988} and the tendency for TDE hosts to reside in lower mass galaxies \citep[e.g.,][]{Wevers2017, Wevers2019, French2020}. There is also a clear separation between TDEs and AGNs as TDEs have significantly lower galaxy mass $(p_{\rm KS}^{\rm BH} < 0.05)$. While the comparisons with the parent sample are affected by the differing redshift distributions, the comparison between the TDE and AGN sources is more robust. We further explore the nature of the lower mass unknown sources that lie near the TDE hosts in Section \ref{sec:discussion}.

\subsubsection{Balmer Absorption and Emission Properties} \label{subsec:Ha_Hd}

The right panel of Figure \ref{fig:mass_and_HaHd} shows the distribution of the radio variable sources in the H$\alpha$---H$\delta_A$ parameter space. Most sources exhibit strong Balmer absorption $(H\delta_A \gtrsim 3 \rm \AA)$, consistent with the nature of PSB galaxies. The H$\delta_A$ and H$\alpha$ emission distribution (including in the 2D space) of the radio variable sources is broadly similar to the parent PSB sample $(p_{\rm KS}^{\rm BH}>0.05)$. The TDE sources are located toward the lower right region of the diagram, exhibiting strong Balmer absorption and weak H$\alpha$ emission, consistent with the spectroscopic properties commonly observed in TDE host galaxies \citep[see][]{Arcavi2014, French2016, Sheperd2026}. However, the joint H$\delta_A$ and H$\alpha$ emission distribution is statistically indistinguishable between AGN and TDE $(p_{\rm KS}^{\rm BH}>0.05)$, though it must be noted that the AGN and TDE have low number statistics.

\begin{figure*}
    \gridline{
        \fig{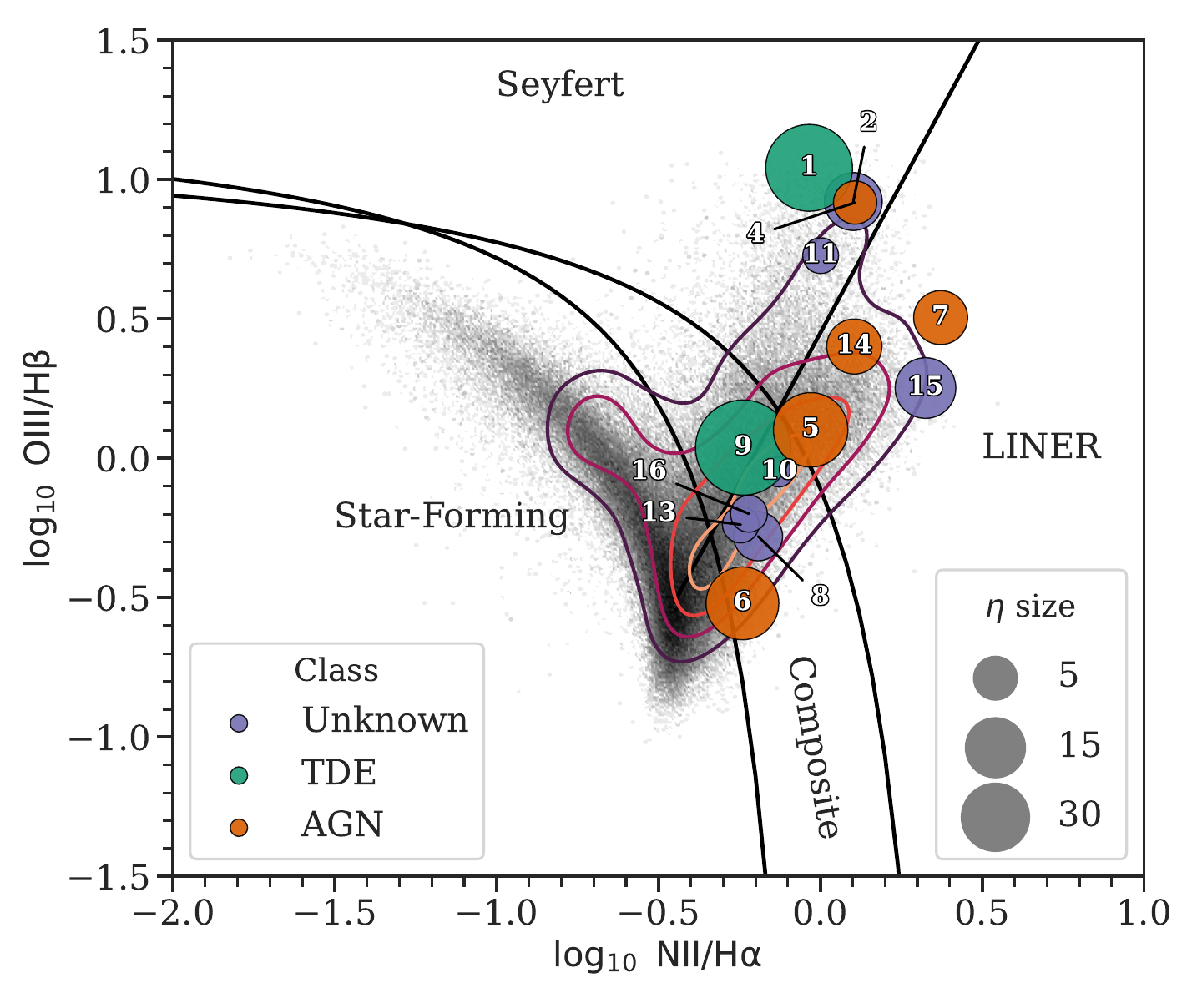}{0.5\textwidth}{}
        \fig{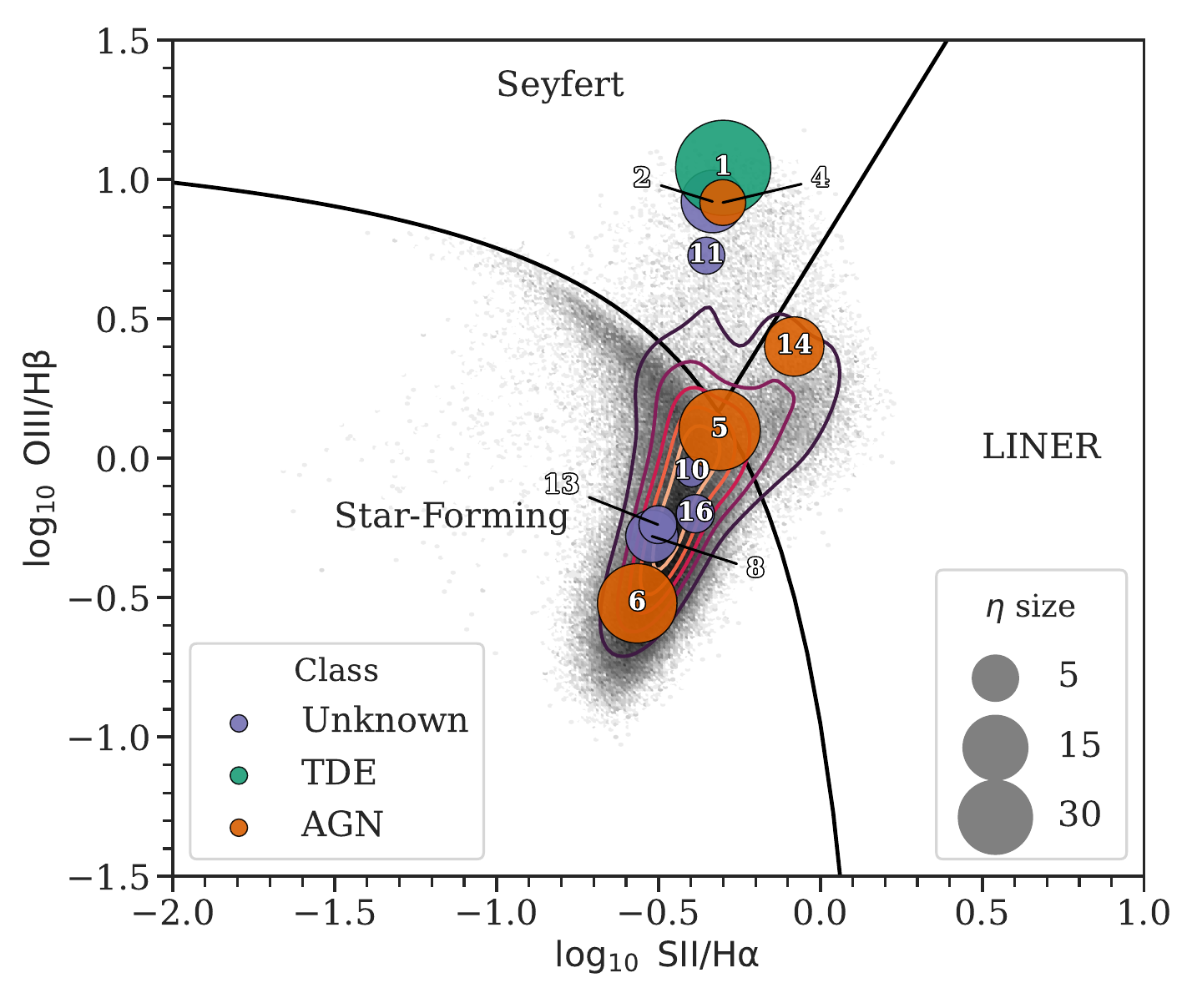}{0.5\textwidth}{}
    }
    \gridline{
        \fig{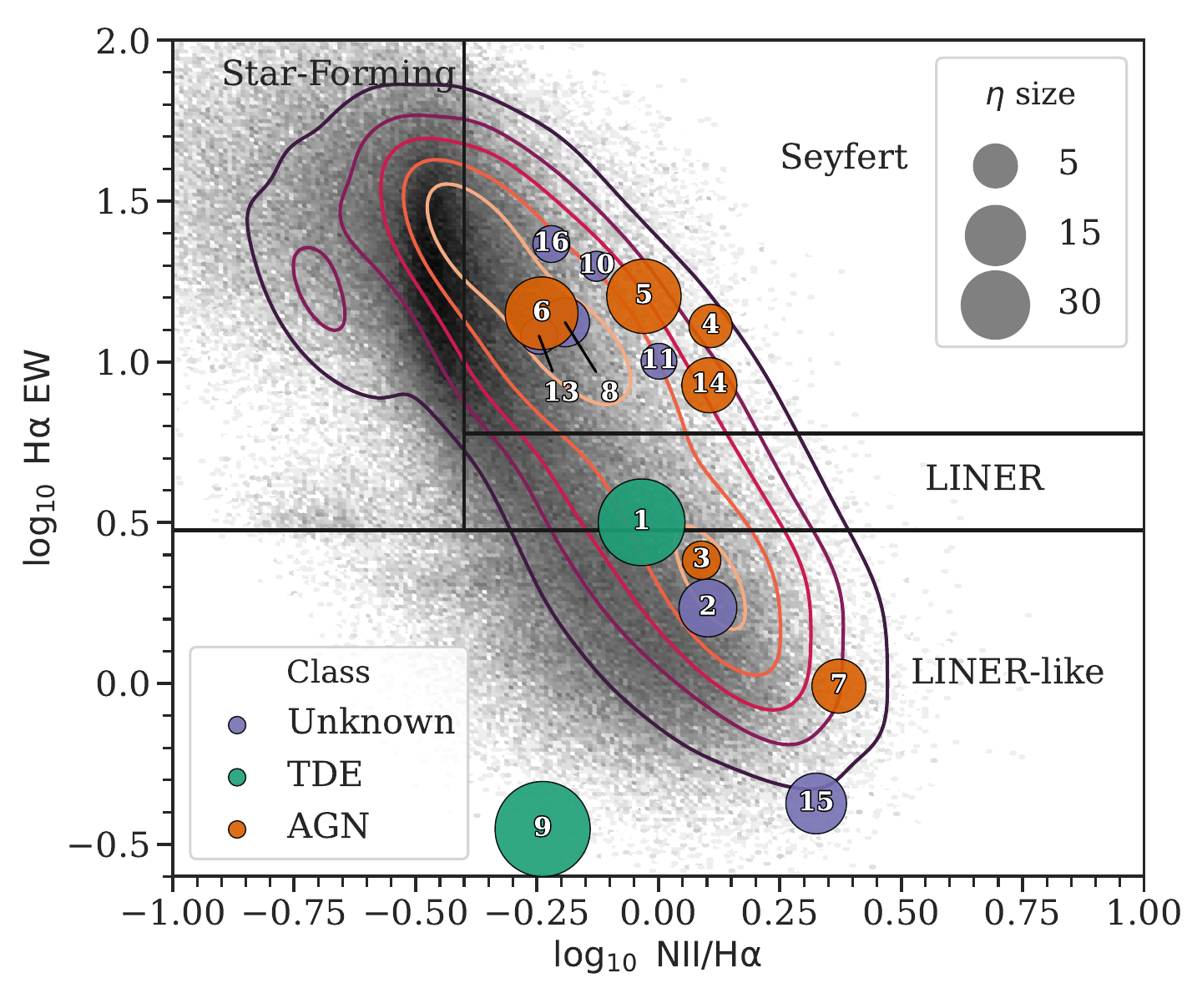}{0.5\textwidth}{}
    }
    \caption{BPT (\textit{top}; \citealt{Baldwin1981, Veilleux1987, Kewley2001, Kauffmann2003}) and WHAN (\textit{bottom}; \citealt{Fernandes2011}) diagrams for our PSB and radio variable sources. Colored points represent the radio variable sources classified as \textit{AGN}, \textit{TDE}, and \textit{Unknown}, while the grayscale background shows the distribution of the MPA-JHU catalog \citep{Kauffmann2003, Brinchmann2004, Tremonti2004}. Contours indicate kernel-density isodensity levels of the parent sample. Marker sizes are log-scaled with $\eta$ and numbers correspond to the source identifiers listed in Table \ref{tab:shortlist_var_metrics}.}
    \label{fig:BPT_and_WHAN}
\end{figure*}

\subsubsection{Optical Emission-Line Diagnostics} \label{subsec:BPT_WHAN}

We use the Baldwin–Phillips–Terlevich \citep[BPT;][]{Baldwin1981, Veilleux1987, Kewley2001, Kauffmann2003} and $\rm W(H\alpha)$ versus [\ion{N}{2}]$\rm/H\alpha$ \citep[WHAN;][]{Fernandes2011} diagrams, shown in Figure~\ref{fig:BPT_and_WHAN}, to investigate the optical emission-line properties of the radio variable sources.

Figure~\ref{fig:BPT_and_WHAN} shows that most of the radio variable sources lie in the composite or LINER regions of the BPT diagram and in the Seyfert region of the WHAN diagram. AGNs emission-line properties are broadly consistent with ionization associated with AGN activity. While TDEs can occupy similar regions in the diagrams, they typically exhibit weaker emission-line strengths, indicating a lack of long-lived gas accretion.

To quantify potential differences between the radio variable sources and the parent PSB sample, we compared the distributions of the emission-line ratios used in the BPT diagram. All distributions are statistically indistinguishable between the two samples $(p_{\rm KS}^{\rm BH}>0.05)$. This means that the radio variable sources population is spread out in all Seyfert, star-forming, and LINER regions. This behavior is seen throughout all the BPT and WHAN diagrams.


\section{Discussion} \label{sec:discussion}

\subsection{Potential AGN \& TDE Candidates}
\label{sec:possibletde}

To identify the unclassified radio variable sources, we adopt a scheme based on host galaxy stellar masses and optical diagnostics from the BPT and WHAN diagrams.

\begin{enumerate}
    \item \textit{Likely AGN}: $\log(M_\star/M_\odot)\geq10.5$.
    \item \textit{Likely AGN, but plausible TDE}: $\log(M_\star/M_\odot)<10.5$, with Seyfert classifications in both the BPT and WHAN diagrams.
    \item \textit{Likely TDE}: $\log(M_\star/M_\odot)<10.5$ in combination with flare strength and other host properties as described below. 
\end{enumerate}

It must be noted that we do not regard the AGN and TDE interpretations as mutually exclusive, as a TDE may occur in a galaxy hosting a pre-existing AGN \citep[e.g.,][]{Blanchard2017, Chan2019, Kaur2025, Dgany2026arXiv}. Moreover, this scheme assesses only the relative likelihood of an AGN or TDE origin and further multi-wavelength analysis is required to confirm the class of each candidate.

Based on this scheme, we identify sources \#8, \#10, \#13, and \#16 as likely AGNs; source \#11 as a likely AGN but plausible TDE; sources \#2 and \#15 as likely TDEs. The AGN interpretation for sources \#8, \#10, \#13, and \#16 is further supported by their Seyfert classifications in the WHAN diagram. Sources \#8 and \#11 have also been previously classified as narrow-line AGNs \citep{miliquas}. We additionally consider the previously classified AGN, source \#7, as a plausible TDE candidate. We discuss sources \#2, \#7, \#11, and \#15 further below

Source \#2 is a strong TDE candidate in the sample. It exhibits the second highest $\eta$ among the unknown sources, resides in a low-mass host, and displays strong Balmer absorption together with weak H$\alpha$ emission. In addition, the source was undetected in FIRST, but exhibits a significantly increased radio flux density in VLASS epochs \citep[source PSB0800 in][]{French2025}, indicating the appearance of a radio flare. Although the source occupies the Seyfert region of the BPT diagram, this has been seen in some TDE host galaxies \citep[e.g.,][]{French2020, Somalwar2025, Dgany2026arXiv} and is still classified as LINER-like in the WHAN diagram. Together with its relatively low stellar mass ($\log M_\star/M_\odot \lesssim 10.5$) and currently unclassified status, these properties make source \#2 a plausible and intriguing TDE candidate. 

Source \#15 is another strong TDE candidate. It exhibits the highest variability metrics among the unknown sources, with weak H$\alpha$ emission and strong H$\delta_A$ absorption. It occupies the LINER/LINER-like regions in the BPT \& WHAN diagrams. In addition, it appears to be brightening (Figure~\ref{fig:vlass_images_2}), consistent with the rise phases of radio flares. Moreover, the optical flare reported in TNS \citep{TNS_AT2023cmt} provides further support for its TDE nature. Together with its low stellar mass ($\log M_\star/M_\odot \lesssim 10.5$) and currently unclassified status, these properties make source \#15 a strong TDE candidate. 

Source \#11 shows weaker, though still plausible, evidence for TDE-like origin. In particular, it has weak H$\alpha$ emission and strong H$\delta_A$ absorption and its stellar mass remains relatively low ($\log M_\star/M_\odot \lesssim 10.5$). Like source \#2, source \#11 was also undetected in FIRST, but exhibits substantially enhanced radio emission in the VLASS epochs \citep[source SPOG1033 in][]{French2025}, consistent with the behavior of a radio transient. At the same time, an AGN-related origin for at least part of the emission cannot be excluded. Source \#11 occupies the Seyfert region in both the BPT and WHAN diagrams and has been previously classified as a narrow-line AGN \citep{miliquas}. Although its WHAN classification disfavors ionization dominated by post-AGB stars \citep{Fernandes2011}, radiative shocks remain difficult to rule out, since they can produce optical emission line ratios similar to those expected from photoionization \citep{Ji2020}. Thus, the observed line ratios are consistent with AGN ionization, but are not uniquely indicative of it. While the evidence for a TDE origin is therefore less compelling, its host galaxy properties are broadly consistent with those commonly associated with TDEs, warranting further investigation.

We also consider source \#7 as a potential TDE, despite its previous classification as an AGN by \citet{Hardcastle2025}, which relies on its radio emission and does not distinguish between Seyfert and LINER. In particular, source \#7 has a low stellar mass ($\log M_\star/M_\odot = 9.942$), exhibits weak H$\alpha$ emission and strong H$\delta_A$ absorption, and occupies the LINER/LINER-like regions in both the BPT and WHAN diagrams. Additionally, source \#7 has higher $V_s$ and $m$ values than source \#2, and its radio flux density declines across the VLASS epochs (Figure~\ref{fig:vlass_images_1}), consistent with a fading radio TDE. Although an AGN origin cannot be ruled out, the radio emission used for its previous AGN classification may have originated from a past TDE.

\subsection{Radio TDE Rates} \label{subsec:tde_rates}

Our calculation of the radio TDE rates in PSB galaxies estimated the TDE occurrence rate is around $(7.0 \pm 4.0) \times10^{-5} \ \rm \ galaxy^{-1} \ yr^{-1}$ (Section~\ref{subsec:radio_var_identification}). Including the two strongest candidates (sources \#2 and \#15) increases this estimate to $\sim(1.2 \pm 0.5)\times10^{-4}\ \rm \ galaxy^{-1} \ yr^{-1}$, while including all three candidates (counting sources \#11) yields $\sim(1.4 \pm 0.6)\times10^{-4}\ \rm \ galaxy^{-1} \ yr^{-1}$. In comparing these rates to past works, we consider the fraction of TDEs that produce radio flares, the limitations of the VLASS data in detecting radio flares from TDEs (both of which will act to decrease the observed rate), as well as the increased rate of TDEs in PSB galaxies. Our inferred TDE rates are higher than the average TDE rate estimated for the general galaxy population across optical \citep[$\sim3.2\times10^{-5}\ {\rm galaxy^{-1}\ yr^{-1}}$;][]{Yao2023}, mid-infrared \citep[$\sim2.0\times10^{-5}\ {\rm galaxy^{-1}\ yr^{-1}}$;][]{Masterson2024}, and X-ray wavelengths \citep[$\sim1.1\times10^{-5}\ {\rm galaxy^{-1}\ yr^{-1}}$;][]{Sazonov2021}, but remain below the estimated enhanced optical TDE rate for PSB galaxies \citep[$\sim6\times10^{-4} - 3\times10^{-3}\ {\rm galaxy^{-1}\ yr^{-1}}$;][]{French2025}. The latter rate comes from scaling the optical TDE rate of \citet{Yao2023} with the $\sim20-100\times$ scaling factor TDE enhancement for PSB galaxies \citep[e.g.][]{Arcavi2014, French2016, French2020}. Comparing our estimated radio TDE rates $(\sim 7.0 \times 10^{-5} - 1.4 \times 10^{-4} \ \rm galaxy^{-1} \ yr^{-1})$ with the optical TDE rates inferred for PSB galaxies suggests that the radio TDEs identified here represent $\sim2\%-23\%$ of the expected TDE population in PSBs. This fraction is likely affected by incompleteness in our radio selection, and limitations from the cadence and sensitivity of VLASS. 

Given the potential incompleteness of our radio selection, we cannot confirm or rule out whether there may be an enhanced incidence of radio TDEs in PSBs. If present, the higher incidence may provide meaningful insight into their nuclear environments. If PSBs have unusual CNM compared to other galaxies, this could affect the rate of radio TDEs. Radio emission is produced by the interaction of TDE outflows with the CNM. Because of this, radio observations are sensitive to and have been used to probe the density and structure of the CNM, extending to sub-parsec scales that are otherwise difficult to access \citep[see][and references therein]{Alexander2016,Alexander2020}. For example, radio modeling of ASASSN-14li implied a steep circumnuclear density profile, $\rho\propto r^{-2.5}$, on scales of $\sim0.01$ pc, suggesting that the CNM is strongly concentrated toward the central SMBH \citep{Alexander2016}. AT 2018cqh provides another example, with its  unusual radio evolution, that suggests an interaction between the TDE outflow and dense circumnuclear clouds \citep{Yang2025_AT2018cqh}. In PSB galaxies, this connection may be interesting as some systems retain centrally concentrated molecular-gas reservoirs on sub-kpc scales \citep{Smercina2022,Otter2022}. Additionally, several nearby PSBs have been observed to host compact obscured nuclei (CONs), such as IC860 \citep{Aalto2019,Luo2022}, NGC1277 \citep{Aalto2020}, and NGC4418 \citep{Falstad2021}, which require high central densities, but may not be representative of the host galaxies for which we can observe TDEs. 

The relationship between TDEs and the CNM may be bidirectional. While a pre-existing dense CNM can enhance radio emission, outflows from TDEs (or AGNs) may in turn shock or redistribute or evacuate gas in the surrounding CNM. As such, repeated TDEs may modify the surrounding nuclear environment \citep{Guillochon2026arXiv}. It therefore remains an open question whether the enhanced radio TDE incidence in PSBs reflects only their elevated intrinsic disruption rate, or whether their CNM additionally influences the brightness and detectability of their radio emission. Future deeper radio surveys can test whether the enhanced radio TDE incidence in PSBs is driven primarily by their intrinsic TDE rate or by CNM conditions that may enhance radio detectability.

We consider the sample of TDEs in PSBs with late-time radio flares to test whether these galaxies show a different rate of radio flares. We cross-match the long-term radio TDE sample of \citet{Cendes2024} with the PSB/QBS TDE sample of \citet{Margaret2026}, finding that 3 of 5 events $(\sim60\%)$ have detected radio emission. Given the small sample size, this value is consistent with the estimate by \citet{Cendes2024} that $\sim40\%$ of TDEs exhibit late-time radio emission. The fact that we do not see evidence that PSBs have a lower rate of radio-bright TDEs than other types of host galaxies suggests that the radio TDE rate in PSBs has a similar over-representation as for optical TDEs. 
However, dedicated multi-wavelength follow-up of a larger sample of radio transients and their host galaxies will be needed.


The preference of TDEs for lower-mass galaxies is also reflected in our radio variable sample. As shown in Section~\ref{subsec:ssfr-mass}, the known TDEs classified through multi-wavelength observations (excluding the TDE candidates which are biased due to our use of stellar mass in selection) occupy the lower-mass end of the parent PSB sample, consistent with the broader tendency for observed TDEs to occur in lower-mass host galaxies \citep[e.g.][]{Wevers2017, Wevers2019, French2020}. The tendency for TDEs to occur in galaxies with stellar masses $\sim10^{10} \ M_{\odot}$ is likely due to a peak in the TDE rate around black holes with mass $\sim10^{6} \ M_{\odot}$ \citep{Chang2025, Hannah2025}. This lower-mass black hole preference may favor radio emission, as lower-mass black holes can reach more highly super-Eddington fallback rates, facilitating outflows that interact with the surrounding CNM and produce radio emission \citep[e.g.][]{Strubbe2011, DeColle2012, Stone2016, Alexander2020}. 


\subsection{Impact of AGN Activity}

Previous optical, infrared, and X-ray studies have typically found AGN fractions in PSB galaxies to be a few percent 
\citep{Meusinger2017, Smercina2018, French2023, Almaini2025, Luo2026}. 
Only 515 of the 4997 PSBs (10.3\%) have measurable variability metrics, which contains a combination of true AGN (both variable and not variable), sources with radio emission from star formation, and some sources which may be spurious. When we consider variability as a tracer of AGN activity, we find only $\sim0.12 \pm 0.05\%$ (6 out of 4997 galaxies) are classified as radio variable AGNs, or $\sim0.22 \pm 0.07\%$ (11 out of 4997 galaxies) when all AGN candidates are considered. Among the 515 sources with measurable variability metrics, the corresponding fractions would be $1.17\pm0.48\%$ and $2.14\pm0.64\%$, respectively.
The lower rates of radio AGN activity in the full PSB population likely reflects the fact that radio variability traces only a subset of AGN activity, as well as tracing only part of the duty cycle of an AGN in its radio variable phase. We do not see evidence for a large population of obscured AGN, that would bias optical searches. 


We cross-matched both the parent PSB sample and the radio variable sources with the age catalog of \cite{French2018}, obtaining post-burst age estimates for approximately 25\% of each sample (1225/5023 and 4/16, respectively). The KS test reveals no statistically significant difference between their post-burst age distributions ($p_{\rm KS}^{\rm BH}>0.05$; Table~\ref{tab:ks_tests}), although the small number of matched radio variable sources limits the statistical power of this comparison. However, the absence of a significant difference in the sSFR distributions of the full samples (Section~\ref{subsec:ssfr-mass}) provides complementary evidence that AGN activity may be intermittent throughout the PSB phase.


The observed radio variable sources likely trace intermittent accretion, or the intermittent launching of outflows or jets. Radio jets can inject turbulence into the interstellar medium in galaxies, suppressing star formation \citep{Mukherjee2018, Mandal2021, Mukherjee2025}. Even in radio-quiet AGN, evidence of feedback has been seen from the impact of radio-traced outflows on the interstellar medium \citep{Murthy2019, Venturi2021, Girdhar2022, Murthy2022}. 

To assess the potential impact of the radio variables, we compare the energies to maintain turbulence in PSB galaxies. \citet{Smercina2022} estimated an energy of $\sim10^{55} \ \rm erg$ is required to retain turbulence. \citet{French2023b} inferred a kinetic power of $\sim10^{41} \ \rm erg \ s^{-1}$ for low-velocity molecular outflows, with most are in molecular phase and ionized gas outflows are expected to have significantly less energy \citep{Fodor2025}. \citet{Baron2023} found kinetic powers of $\sim10^{41} \ \rm erg \ s^{-1}$ for ionized gas outflows and $\sim10^{42} \ \rm erg \ s^{-1}$ for neutral atomic outflows. However, the sample in \citet{Baron2023} did not have strict cuts against ongoing star formation, so the sample may include dust-obscured galaxies at earlier stage of quenching.

For each of the 16 radio variables, we use the mean observed VLASS 3 GHz flux density, $\bar{S}_{3 \ \rm GHz}$, and the host redshift, $z$, to estimate the rest-frame spectral luminosity. We adopt a flat cosmology with $H_0 = 70 \ \rm km \ s^{-1} \ Mpc^{-1}$, $\Omega_{\Lambda 0} = 0.7$, and $\Omega_{\rm m0} = 0.3$. Assuming a power-law spectrum $S_\nu \propto \nu^\alpha$ with $\alpha=-0.7$ \citep{Smolcic2017}, we apply the K-correction and extrapolate to 1.4 GHz using
\begin{align}
    L_{3 \ \rm GHz} &= 4 \pi D_L^2(z) \ \bar{S}_{3 \ \rm GHz} \ (1+z)^{-(1+\alpha)}, \\ 
    L_{1.4 \ \rm GHz} &= L_{3 \ \rm GHz} \left(\frac{1.4}{3}\right)^\alpha
\end{align}
where $D_L$ is the luminosity distance. We can convert to the kinetic power using the scaling relation below \citep{Zakamska2014, Smith2020}.
\begin{equation}
    P_{\rm wind} \sim \frac{(1.4 \ \rm GHz) L_{1.4 \ \rm GHz}}{3.6 \times 10^{-5}}
\end{equation}

We find the radio variable sources' wind powers range from $\sim 10^{42} - 10^{45} \ \rm erg \ s^{-1}$. If sustained for $10^5$ years (short AGN duty cycle), the total energy would be $\sim10^{54}-10^{57} \ \rm erg$, enough to power gas outflows and replenish turbulence. Ultimately, this may act to suppress star formation efficiency, as observed for many PSB galaxies \citep{Rowlands2015,French2015, Alatalo2016b,Smercina2022, Luo2022, French2023b}. 

An open question is whether these radio variable sources evolve into the more luminous radio galaxy population commonly observed in massive quiescent galaxies. Radio-loud AGN in quiescent systems frequently exhibit extended jets and lobes that are thought to provide maintenance-mode feedback, preventing the cooling of circumgalactic gas and suppressing subsequent star formation \citep{Best2005,Heckman2014}. In contrast, the radio variable sources identified here are predominantly compact and unresolved at VLASS resolution. Therefore, they may represent an earlier stage of radio activity before large-scale radio structures develop, or a lower-luminosity mode of AGN activity. Another possibility is that these sources are not simply young radio galaxies, but instead short-lived radio sources whose jets fade before expanding to an extended radio galaxy \citep{Readhead2024}. Distinguishing between these possibilities will require higher resolution radio imaging and continued monitoring through current and future radio surveys, which will enable tracking the evolution of these radio variable AGNs in PSB galaxies over decadal timescales.



\section{Conclusion} \label{sec:conclusion}
We use multi-epoch VLASS observations to search for radio variability in 5039 PSB galaxies, with 4997 galaxies having 3 or more VLASS epochs coverage. We use three variability metrics ($V_s$, $m$, and $\eta$) followed by visual inspection and find 16 radio variable sources. In the following, we summarize our findings of the 16 radio variable sources:

\begin{itemize}
    \item Radio variability is rare among PSB galaxies, with only $\sim0.32 \pm 0.08\%$ of the parent PSB sample exhibiting significant radio variability. The final sample of radio variable sources consists of 6 AGNs, 3 TDEs, and 7 currently unclassified sources.
    
    \item We measure an overall radio variability rate along the $\sim8.5$ years of multi-epoch VLASS to be $\sim (3.7 \pm 0.9)\times10^{-3} \ \rm galaxy^{-1} \ yr^{-1}$ among the samples that have valid variability metrics ($N=515$) and $\sim (3.7 \pm 0.9)\times10^{-4} \ \rm galaxy^{-1} \ yr^{-1}$ relative to the parent sample ($N=4997$). 

    \item We find evidence that AGNs and TDEs occupy different regions of parameter spaces. In particular, TDEs tend to exhibit larger variability amplitudes and have significantly lower host galaxy mass $(p_{\rm KS}^{\rm BH} < 0.05)$, indicating that the variability metrics combined with the host galaxy properties may help in distinguishing between these populations.

    \item We identify three plausible TDEs, despite not having been classified as such in multi-wavelength observations. Comparing our estimated rates $(\sim 7.0 \times 10^{-5} - 1.4 \times 10^{-4} \ \rm galaxy^{-1} \ yr^{-1})$ with the TDE rates inferred for PSB galaxies suggests that the radio TDEs detected here represent around $\sim2\%-23\%$ of the expected TDE population in PSB galaxies. 
    
    \item Optical spectroscopic diagnostics place most of the radio variable sources within the composite or LINER regions for the BPT and Seyfert region for the WHAN diagrams. AGNs generally exhibit line ratios and emission strengths consistent with ongoing nuclear activity, supporting evidence of an AGN origin. Meanwhile, TDEs, despite often occupying AGN-like regions of the diagnostic diagrams, typically exhibit weaker emission-line strengths, consistent with a lack of long-lived gas accretion.

    \item The age and sSFR distributions of the radio variable sources and the parent PSB population are statistically indistinguishable, although the age comparison is limited by small-number statistics. This suggests that radio variability may trace an intermittent AGN duty cycle throughout the PSB phase. Moreover, the expected energy outflows from the radio variable sources are sufficient to replenish turbulence and unbind observed gas reservoirs commonly seen in PSBs. Whether these compact radio variable sources evolve into the more luminous radio galaxies commonly found in massive quiescent systems remains an open question for future radio surveys and follow-up observations. 
    
\end{itemize}

Overall, our results demonstrate that multi-epoch, wide-area radio surveys provide a powerful tool for identifying radio variable sources, including AGN and TDE activity. Future radio surveys with improved sensitivity and cadence will yield more representative samples of radio variables and transients and enable tighter constraints on the occurrence rates of radio flares or other forms of variable activity.


\begin{acknowledgements}

    We thank the anonymous reviewer, whose comments and suggestions improved this work.
    
    F. and K.D.F. acknowledge support from NSF grant AST 2307375. M.S. and M.E.V. acknowledge support from NSF grant AST 22-06164. S.M. acknowledges support from grants NASA ADAP 80NSSC24K0666 and NASA NuSTAR data analysis funding 1729326. J.T.H. acknowledges support from NASA through the NASA Hubble Fellowship grant HST-HF2-51577.001-A, awarded by STScI. STScI is operated by the Association of Universities for Research in Astronomy, Incorporated, under NASA contract NAS5-26555.

    The National Radio Astronomy Observatory and Green Bank Observatory are facilities of the U.S. National Science Foundation operated under cooperative agreement by Associated Universities, Inc.
    
    This research has made use of the CIRADA cutout service at URL \href{http://cutouts.cirada.ca}{cutouts.cirada.ca}, operated by the Canadian Initiative for Radio Astronomy Data Analysis (CIRADA). CIRADA is funded by a grant from the Canada Foundation for Innovation 2017 Innovation Fund (Project 35999), as well as by the Provinces of Ontario, British Columbia, Alberta, Manitoba and Quebec, in collaboration with the National Research Council of Canada, the US National Radio Astronomy Observatory and Australia’s Commonwealth Scientific and Industrial Research Organisation.

    We acknowledge the use of ChatGPT (GPT-5.5) for language editing to improve the wording and readability of portions of the manuscript. ChatGPT was also used to assist in refining certain figures presented in this work.

\end{acknowledgements}

\facilities{VLA}
\software{\texttt{Astropy} \citep{astropy:2013, astropy:2018, astropy:2022}, \texttt{NumPy} \citep{harris2020array}, \texttt{Pandas} \citep{mckinney-proc-scipy-2010, reback2020pandas}, \texttt{SciPy} \citep{2020SciPy-NMeth}, \texttt{Matplotlib} \citep{Matplotlib}}


\bibliography{main}{}
\bibliographystyle{aasjournalv7}

\appendix 
\restartappendixnumbering
\section{Properties of the Radio Variable Sources}

Table \ref{tab:ks_tests} summarizes the KS tests, corrected with the Benjamini–Hochberg False Discovery Rate, of the host galaxy properties. Table \ref{tab:shortlist_var_metrics} shows the properties of the radio variable sources. 

\begin{deluxetable}{lllcc}[b]
\tablecaption{KS tests of the host galaxy properties\label{tab:ks_tests}}
\tablehead{
    \colhead{Quantity} &
    \colhead{Category 1} &
    \colhead{Category 2} &
    \colhead{$p_{\rm KS}^{\rm BH}$} &
    \colhead{Significant}
}
\startdata
Redshift & Parent & Radio Variable & \textbf{0.037} & \textbf{Yes} \\
Age$^\dagger$ & Parent & Radio Variable & 0.691 & No \\
$\log M_\star$$^\ddagger$ & Parent & AGN & 0.736 & No \\
$\log M_\star$$^\ddagger$ & Parent & TDE & \textbf{0.011} & \textbf{Yes} \\
$\log M_\star$$^\ddagger$ & Parent & Radio Variable & 0.181 & No \\
$\log M_\star$ & AGN & TDE & \textbf{0.048} & \textbf{Yes} \\
$\log \mathrm{sSFR}$ & Parent & Radio Variable & 0.152 & No \\
$\mathrm{H}\delta_A$ & Parent & Radio Variable & 0.449 & No \\
$\mathrm{H}\delta_A$ & AGN & TDE & 0.988 & No \\
$\mathrm{H}\alpha$ EW & Parent & Radio Variable & 0.702 & No \\
$\mathrm{H}\alpha$ EW & AGN & TDE & 0.667 & No \\
$\log([\mathrm{O\,III}]/\mathrm{H}\beta)$  & Parent & Radio Variable & 0.398 & No \\
$\log([\mathrm{O\,III}]/\mathrm{H}\beta)$ & AGN & TDE & 0.810 & No \\
$\log([\mathrm{S\,II}]/\mathrm{H}\alpha)$ & Parent & Radio Variable & 0.800 & No \\
$\log([\mathrm{S\,II}]/\mathrm{H}\alpha)$ & AGN & TDE & 0.800 & No \\
$\log([\mathrm{N\,II}]/\mathrm{H}\alpha)$ & Parent & Radio Variable & 0.116      & No\\
$\log([\mathrm{N\,II}]/\mathrm{H}\alpha)$ & AGN & TDE & 0.286      & No\\
$(\log M_\star, \rm  Redshift)$   & Parent & Radio Variable & \textbf{0.001}          & \textbf{Yes} \\
$(\log M_\star, \log \mathrm{sSFR})$$^\ddagger$   & Parent & Radio Variable & 0.079          & No \\
$(\mathrm{H}\alpha \ \mathrm{EW}, \mathrm{H}\delta_A)$   & Parent & Radio Variable & 0.584          & No \\
$(\mathrm{H}\alpha \ \mathrm{EW}, \mathrm{H}\delta_A)$   & AGN & TDE & 0.584          & No \\
\enddata
\tablecomments{The parent sample excludes the 16 radio variable hosts. The joint stellar mass---sSFR comparison uses a 2D KS test. $^\dagger$ The age comparison uses $\sim25\%$ of each sample (1225/5023 for the parent sample and 4/16 for the radio variable hosts). $^\ddagger$ It must be noted that these comparisons may be affected by the redshift offset.}
\end{deluxetable}

\begin{deluxetable}{llcccccccc}[!h]
\tablecaption{Properties of the Radio Variable Sources\label{tab:shortlist_var_metrics}}
\tablehead{
\colhead{No.} &
\colhead{Source Name\tablenotemark{a}} &
\colhead{Type\tablenotemark{b}} &
\colhead{R.A.\tablenotemark{c}} &
\colhead{Decl.\tablenotemark{c}} &
\colhead{$z$\tablenotemark{c}} &
\colhead{$\log(M_\star/M_\odot)$\tablenotemark{d}} &
\colhead{$\eta$} &
\colhead{$V_s$} &
\colhead{$m$}   \\[-6pt]
\colhead{} & 
\colhead{} & 
\colhead{} &
\colhead{(deg)} &
\colhead{(deg)} &
\colhead{} & 
\colhead{} & 
\colhead{} & 
\colhead{} & 
\colhead{} 
}
\startdata
1. & AT 2018cqh & TDE$^{{8}}$ & 38.445564 & -1.024540 & 0.04906 & 9.469 & 236.17 & 17.83 & 1.251 \\
2. & VLASS1QLCIR & Unknown & 120.067070 & 29.471422 & 0.04527 & 9.978 & 14.09 & 4.28 & 0.188 \\
 & J080016.11+292817.2 & & & & & & & & \\
3. & VLASS1QLCIR & AGN$^{2}$ & 123.564300 & 8.233306 & 0.24471 & 11.264 & 4.03 & 2.93 & 0.133 \\
 & J081415.42+081400.0 & & & & & & & & \\
4. & VLASS1QLCIR & AGN$^{{1, 4}}$ & 128.531660 & 29.144420 & 0.14138 & 10.359 & 5.26 & 3.24 & 0.277 \\
 & J083407.60+290839.9 & & & & & & & & \\
5. & VLASS1QLCIR & AGN$^{5, {10}}$ & 129.600040 & 25.754532 & 0.01847 & 10.385 & 61.73 & 10.99 & 0.220 \\
 & J083824.09+254516.6 & & & & & & & & \\
6. & VLASS1QLCIR & AGN$^{{5, 7, 10}}$ & 135.758940 & 40.433980 & 0.02878 & 10.599 & 52.66 & 8.24 & 0.212 \\
 & J090302.16+402601.7 & & & & & & & & \\
7. & VLASS1QLCIR & AGN$^{{9, 10}}$ & 140.096590 & 39.677527 & 0.06896 & 9.942 & 10.53 & 4.59 & 0.731 \\
 & J092023.21+394039.0 & & & & & & & & \\
8. & VLASS1QLCIR & Unknown & 148.550350 & 60.908000 & 0.11288 & 11.407 & 7.47 & 4.73 & 0.289 \\
 & J095412.09+605428.4 & & & & & & & & \\
9. & AT 2018hyz & TDE$^3$ & 151.711950 & 1.692776 & 0.04573 & 9.638 & 664.16 & 19.45 & 1.329 \\
10. & VLASS1QLCIR & Unknown & 155.428280 & 13.115584 & 0.07630 & 11.092 & 2.73 & 2.80 & 0.115 \\
 & J102142.73+130655.7 & & & & & & & & \\
11. & VLASS1QLCIR & Unknown & 158.442900 & 47.301100 & 0.06220 & 9.835 & 3.51 & 2.54 & 0.229 \\
 & J103346.29+471803.8 & & & & & & & & \\
12. & AT 2018mli / & TDE$^6$ & 166.970160 & 44.362454 & 0.07586 & 9.778 & 4.19 & 2.50 & 0.994 \\
  & AT 2023ywx & & & & & & & & \\
13. & VLASS1QLCIR & Unknown & 182.952750 & 68.484260 & 0.15437 & 11.202 & 3.65 & 3.01 & 0.456 \\
 & J121148.66+682903.1 & & & & & & & & \\
14. & VLASS1QLCIR & AGN$^{{2}}$ & 241.079100 & 27.858187 & 0.16909 & 11.134 & 11.44 & 4.75 & 0.213 \\
 & J160418.96+275129.5 & & & & & & & & \\
 15. & AT 2023cmt & Unknown & 245.114850 & 36.361137 & 0.03011 & 9.378 & 17.63 & 6.78 & 1.625 \\
16. & VLASS1QLCIR & Unknown & 339.725980 & 13.194454 & 0.06281 & 10.607 & 3.71 & 3.30 & 0.196 \\
 & J223854.27+131140.5 & & & & & & & & 
\enddata
\tablenotetext{a}{
Sources are labeled by their VLASS Epoch 1 name from \cite{Gordon2021}. For sources not cataloged in VLASS Epoch 1, the names assigned by TNS are used instead.}
\tablenotetext{b}{References: (1) \cite{vv10}; (2) \cite{Best2012}; (3) \cite{TDE2018hyz_classification}; (4) \cite{WISE_AGN_Catalog}; (5) \cite{Zaw2019}; (6) \cite{Classification_AT2018mli}; (7) \cite{miliquas}; (8) \cite{AT2018cqh_classification}; (9) \cite{Hardcastle2025}; (10) \cite{Peca2026}}
\tablenotetext{c}{Coordinates and redshifts are from the SDSS main galaxy sample \citep{Aihara2011}}
\tablenotetext{d}{Stellar masses are from the MPA-JHU catalog \citep{Kauffmann2003, Brinchmann2004, Tremonti2004}}
\end{deluxetable}

\section{Multi-epoch VLASS Images and Light Curves of the  Radio Variable Sources}

The VLASS images and light curves for each radio variable source are shown in Figure \ref{fig:vlass_images_1} and  \ref{fig:vlass_images_2}.

\begin{figure*}[htb!]
\vspace*{-0.4cm}
\caption{Multi-epoch VLASS QL and SE cutout images $(1' \times 1')$ of the shortlisted radio variable sources. Each row shows one source, labeled by its VLASS Epoch 1 name from \cite{Gordon2021} (or its TNS name for the four sources not cataloged in Epoch 1), with VLASS images (left) and the estimated radio light curve (right). In the light curves, black, yellow, and red points indicate \textit{Good}, \textit{Caution}, and \textit{Bad} measurements, respectively. See Section~\ref{sec:VLASS_Obs} and Table~\ref{tab:single_epoch_rules} for details.}
    \fig{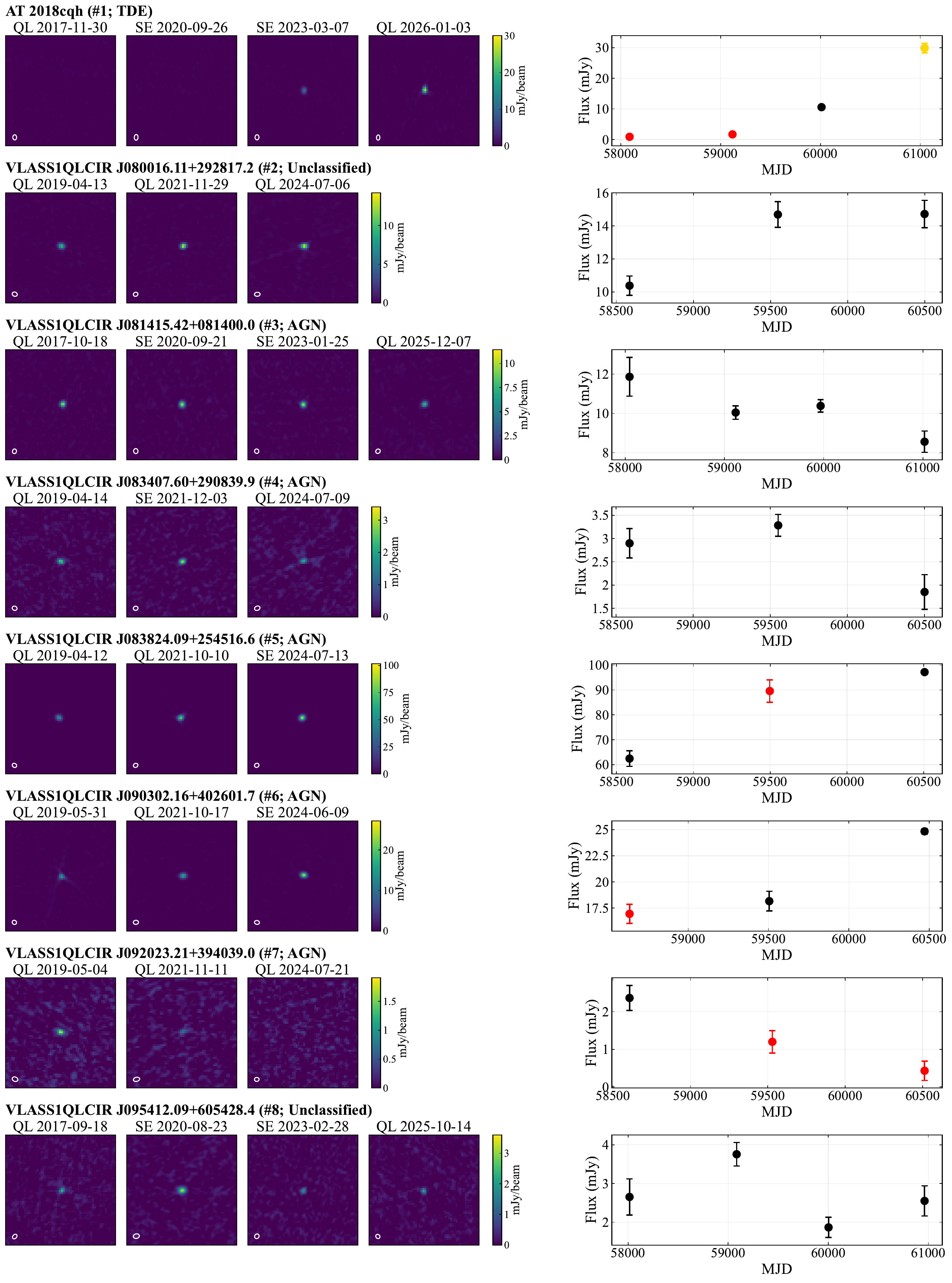}{\textwidth}{}  
  \label{fig:vlass_images_1}
\end{figure*}

\begin{figure*}[htb!]
    \caption{Continued from Figure~\ref{fig:vlass_images_1}}
    \fig{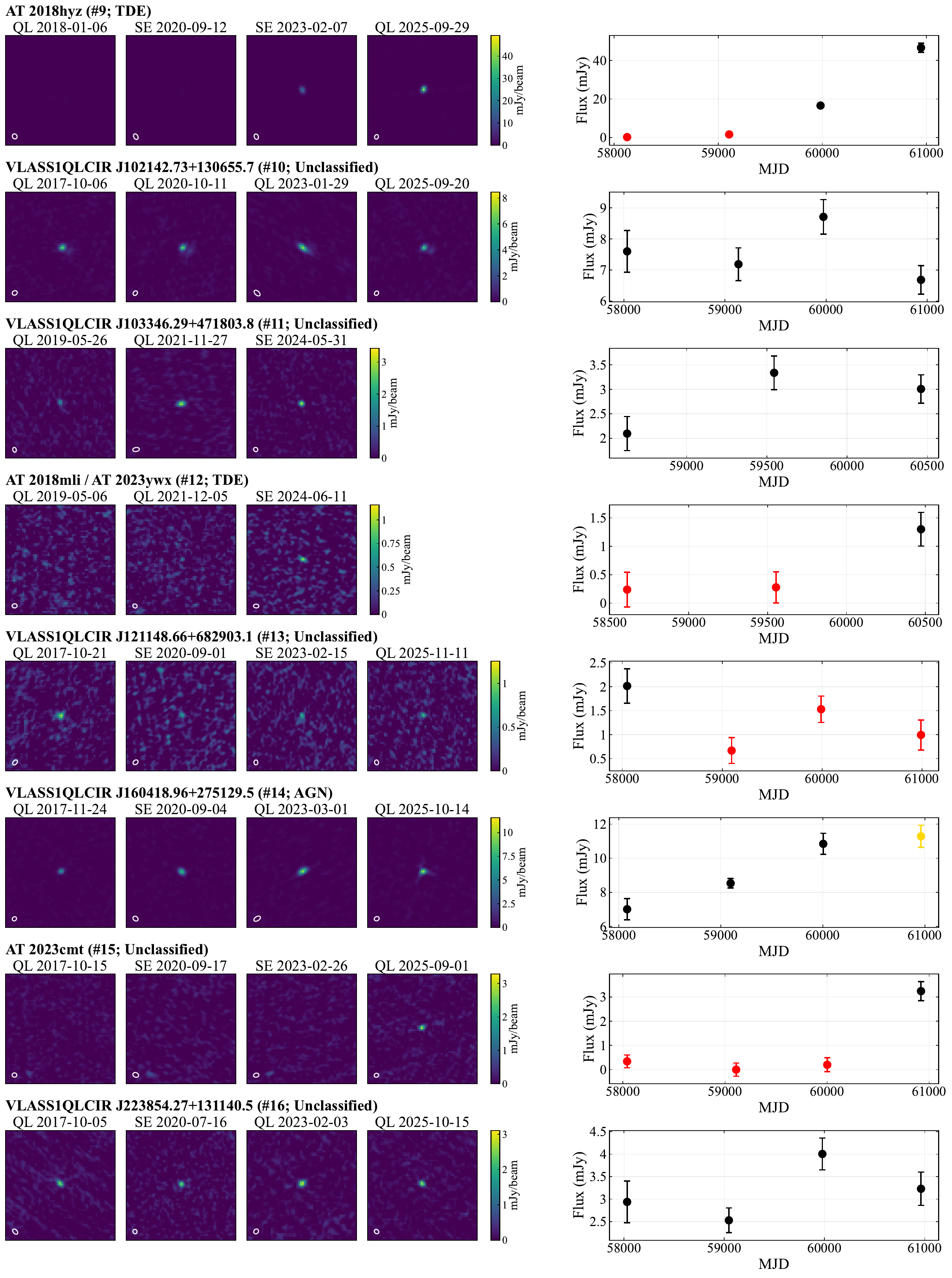}{\textwidth}{}
  \label{fig:vlass_images_2}
\end{figure*}



\end{document}